\documentclass[aps,prd,superscriptaddress,nofootinbib,amsmath,amsfonts,preprintnumbers,groupedaddress,showpacs,10pt,english,preprintnumbers]{revtex4-2}
\usepackage{amsmath}
\usepackage{amssymb}
\DeclareMathOperator{\diag}{diag}
\usepackage{babel}
\usepackage{wrapfig}
\usepackage{cancel}
\usepackage{dblfloatfix}
\usepackage{float}
\usepackage{placeins}
\usepackage{amsthm}
\usepackage{caption}
\usepackage{relsize,exscale}
\makeatletter

\newcommand{\beq}{\begin{equation}}
\newcommand{\eeq}{\end{equation}}
\newcommand{\bea}{\begin{eqnarray}}
\newcommand{\eea}{\end{eqnarray}}

\newcommand{\dd}{\text{d}}
\newcommand{\comm}[1]{}

\usepackage{array,multirow,graphicx}
\usepackage{dcolumn}
\usepackage{newlfont}
\usepackage{bm}
\usepackage[hidelinks]{hyperref}
\usepackage[figtopcap]{subfigure}
\usepackage{xcolor}

\usepackage{scalerel}
\usepackage{tikz}
\usetikzlibrary{svg.path}
\tikzset{
  orcidlogo/.pic={
    \fill[black] svg{M256,128c0,70.7-57.3,128-128,128C57.3,256,0,198.7,0,128C0,57.3,57.3,0,128,0C198.7,0,256,57.3,256,128z};
    \fill[white] svg{M86.3,186.2H70.9V79.1h15.4v48.4V186.2z}
                 svg{M108.9,79.1h41.6c39.6,0,57,28.3,57,53.6c0,27.5-21.5,53.6-56.8,53.6h-41.8V79.1z M124.3,172.4h24.5c34.9,0,42.9-26.5,42.9-39.7c0-21.5-13.7-39.7-43.7-39.7h-23.7V172.4z}
                 svg{M88.7,56.8c0,5.5-4.5,10.1-10.1,10.1c-5.6,0-10.1-4.6-10.1-10.1c0-5.6,4.5-10.1,10.1-10.1C84.2,46.7,88.7,51.3,88.7,56.8z};}}
\newcommand\orcid[1]{\href{https://orcid.org/#1}{\mbox{\scalerel*{
\begin{tikzpicture}[yscale=-1,transform shape]
\pic{orcidlogo};
\end{tikzpicture}
}{|}}}}
\begin{document}

\preprint{KEK-TH-2900, KEK-Cosmo-0440}
\title{Mixed multipolar absorption of Schwarzschild black holes in parity-odd cubic gravity}
\author{G. G. L. Nashed}
\email{nashed@bue.edu.eg}
\affiliation{Centre for Theoretical Physics, The British University in Egypt, P.O. Box 43, El Sherouk City, Cairo 11837, Egypt}
\author{Shin'ichi Nojiri}
\email{nojiri@nagoya-u.jp}
\affiliation{KEK Theory Center, Institute of Particle and Nuclear Studies, High Energy Accelerator Research Organization (KEK), Oho 1-1, Tsukuba, Ibaraki 305-0801, Japan}
\affiliation{Kobayashi-Maskawa Institute for the Origin of Particles and the Universe, Nagoya University, Nagoya 464-8602, Japan}
\date{}

\begin{abstract}
We calculate gravitational-wave absorption by a Schwarzschild black hole in a purely metric effective theory with a parity-odd curvature-cubed interaction. At first order in its coupling, the two GR-connected polarizations mix. Their conserved energy current and a deformation of the Chandrasekhar operator constrain the absorption matrix at fixed $\ell\geq2$ to a single real response function $c_\ell(\varepsilon)$ multiplying $\sigma_x+(\varepsilon/\kappa_\ell)\sigma_y$, where $\varepsilon=2GM\omega$ and $\kappa_\ell=(\ell-1)\ell(\ell+1)(\ell+2)/6$. A convergent static Green integral yields the low-frequency coefficients, including $-72$ for the quadrupole and $568392-57600\pi^2$ for the octupole. Real-frequency scattering recovers these limits and yields distinct zeros of the coupling-linear response for $\ell=2,3,4$. For circularly polarized plane waves, the fixed-multipole asymmetry is $-\eta\varepsilon c_\ell/\kappa_\ell$, where $\eta=\alpha_o/(2GM)^4$. Linear and unpolarized plane waves have vanishing first-order corrections at each fixed multipole. The sum over $\ell=2,3,4$ shifts the circular-asymmetry zero slightly above the quadrupole value. The calculation applies within the low-energy effective theory at fixed multipole. At fixed dimensionless frequency, the circular quadrupole absorption asymmetry falls as $M^{-4}$, reaching about $0.11\%$ for the Cygnus X-1 mass benchmark at $\varepsilon=0.10$ and $|\alpha_o|^{1/4}=10\,\mathrm{km}$. At the same coupling, the predicted GW150914 fractional ringdown splitting is $1.35\times10^{-4}$, below the reported sensitivity. For GW250114, the first-order projected likelihood falls to about one tenth of its GR value at $|\alpha_o|=6.80\times10^6\,\mathrm{km}^4$ before applying a coupling prior. The inferred upper quantiles depend on the adopted prior ceiling.
\end{abstract}

\maketitle

\section{Introduction}

The Regge--Wheeler and Zerilli equations govern the axial and polar gravitational perturbations of Schwarzschild in general relativity (GR) \textcolor{blue}{\cite{ReggeWheeler1957, Zerilli1970}}. The Chandrasekhar transformation relates the two equations and ensures equal transmission probabilities \textcolor{blue}{\cite{Chandrasekhar1975, GlampedakisJohnsonKennefick2017}}. Frequency-domain absorption and emission calculations use these transmission factors \textcolor{blue}{\cite{TeukolskyPress1974, Page1976}}. In the time domain, tidal heating is described in terms of the electric and magnetic tides \textcolor{blue}{\cite{Poisson2004}}. Dissipation also enters the worldline description through tidal response functions \textcolor{blue}{\cite{Goldberger, SakethZhouIvanov2024, Katagiri2025, Chakraborty2026}}.

A parity-odd interaction allows a mixed electric--magnetic response \textcolor{blue}{\cite{Modrekiladze2023}}. In four spacetime dimensions, the curvature-cubed operator considered here is one of two independent six-derivative pure-metric interactions modulo field redefinitions \textcolor{blue}{\cite{CanoRuiperez2019}}. It preserves the Schwarzschild background at the order considered while coupling the axial and polar waves. Such mixing has been studied in the quasinormal spectrum \textcolor{blue}{\cite{CFHM}}, and parity-odd quartic curvature terms can also mix the two parities \textcolor{blue}{\cite{CardosoKimuraMaselliSenatore2018}}. Order reduction isolates the modes that continuously approach the GR waves when the higher-curvature couplings vanish \textcolor{blue}{\cite{deRhamFrancfortZhang2020}}.

Cano computed the mixed static Love numbers for parity-violating interactions \textcolor{blue}{\cite{CanoLove}}. The parity-even cubic interaction has also been studied in static response \textcolor{blue}{\cite{DeLucaKhouryWong2023}}, and calculations of dissipation or source-driven flux in parity-preserving higher-curvature theories use decoupled gravitational sectors \textcolor{blue}{\cite{Kobayashi, Yang2026, CanoFucitoMoralesRuiperez2026}}. In cosmology, an axion coupled through the Chern--Simons term gives the two gravitational-wave helicities different dispersion relations in Einstein gravity \textcolor{blue}{\cite{Nojiri:2019nar}} and in $F(R)$ gravity \textcolor{blue}{\cite{Nojiri:2020pqr}}. A dynamical Chern--Simons calculation instead involves a propagating pseudoscalar coupled to the axial sector \textcolor{blue}{\cite{Rout2026}}. Here we prescribe incident gravitational waves at infinity and calculate the mixed absorption directly from their transmitted power. The absorbed fraction depends on the relative phase of the incoming parity amplitudes, which makes their common energy-flux normalization essential. The static Love calculation supplies a sign and normalization benchmark for a separate curvature-based check.

We derive the fixed-multipole absorption matrix from the conserved current and a deformed Chandrasekhar operator. The operator determines the phase of the mixed entry, and a static Green integral determines its leading low-frequency magnitude. By matching physical plane-wave polarizations to the parity basis, we also compute the helicity asymmetry of a nonrotating black hole. In Kerr GR, helicity dependence instead arises through the rotation of the background \textcolor{blue}{\cite{Leite2017}}.

Sec.~\textcolor{blue}{\ref{sec:model}} introduces the parity-odd cubic interaction, fixes the normalization conventions, and specifies the domain of the effective theory.
Sec.~\textcolor{blue}{\ref{sec:equations}} derives the coupled master equations from the quadratic action.
Sec.~\textcolor{blue}{\ref{sec:current}} obtains the conserved energy flux and uses it to normalize the leading absorption response.
Sec.~\textcolor{blue}{\ref{sec:static}} establishes the static curvature benchmark.
Sec.~\textcolor{blue}{\ref{sec:teukolsky-check}} presents an independent Teukolsky calculation and calibrates the sign of the mixed response.
Sec.~\textcolor{blue}{\ref{sec:finite-structure}} uses the deformed Chandrasekhar operator to constrain the finite-frequency absorption matrix.
Sec.~\textcolor{blue}{\ref{sec:invariance}} examines how the physical absorption observables behave under field redefinitions.
Sec.~\textcolor{blue}{\ref{sec:interpretation}} relates the mixed dissipative response to coherent combinations of the incoming parity amplitudes.
Sec.~\textcolor{blue}{\ref{sec:plane-wave}} derives the polarization-resolved cross sections and the circular asymmetry.
Sec.~\textcolor{blue}{\ref{sec:numeric}} presents the numerical scattering calculation and its verification.
Sec.~\textcolor{blue}{\ref{sec:multipoles}} extends the analysis to higher multipoles and evaluates the circular asymmetry for the finite sum over $\ell=2,3,4$.
Sec.~\textcolor{blue}{\ref{sec:observational}} presents the astrophysical mass benchmarks and discusses ringdown sensitivity using GW150914 and GW250114.
Sec.~\textcolor{blue}{\ref{sec:discussion}} summarizes the main findings and their range of validity.
Appendix~\textcolor{blue}{\ref{app:multipoles}} gives the general-multipole master equations and operator identities.

\section{Theory and normalization}\label{sec:model}

\subsection{Action, curvature, and orientation}

We work in four spacetime dimensions, with signature $(-,+,+,+)$ and $c=1$. The bulk action is
\begin{equation}
 S=\frac{1}{16\pi G}\int \dd^4x\,\sqrt{-g}
 \left[R+\alpha_o\mathcal O_o\right],
 \label{eq:model-action}
\end{equation}
where the parity-odd interaction is
\begin{align}
 \mathcal O_o
 &=R_{ab}{}^{cd}R_{cd}{}^{ef}\widetilde R_{ef}{}^{ab}
 \nonumber\\
 &=\frac12 R_{ab}{}^{cd}R_{cd}{}^{ef}
       \epsilon_{ef}{}^{mn}R_{mn}{}^{ab}.
 \label{eq:model-odd-contraction}
\end{align}
Thus the dual acts on the first antisymmetric index pair:
\begin{equation}
 \widetilde R^{abcd}
 =\frac12\epsilon^{abmn}R_{mn}{}^{cd},\qquad
 \widetilde R_{ef}{}^{ab}
 =\frac12\epsilon_{ef}{}^{mn}R_{mn}{}^{ab}.
 \label{eq:model-dual}
\end{equation}
Indices are raised and lowered with the spacetime metric. Our Riemann convention, also used in the curvature calculation, is
\begin{align}
 R^a{}_{bcd}
 &=\partial_c\Gamma^a{}_{db}-\partial_d\Gamma^a{}_{cb}
   +\Gamma^a{}_{ce}\Gamma^e{}_{db}
   -\Gamma^a{}_{de}\Gamma^e{}_{cb},
 \nonumber\\
 R_{bd}&=R^a{}_{bad},\qquad R=g^{bd}R_{bd}.
 \label{eq:model-riemann}
\end{align}

For the coordinate order $(\tau,x,z,\phi)$, we choose
\begin{equation}
 \epsilon_{\tau xz\phi}=+\sqrt{-g},\qquad
 \epsilon^{\tau xz\phi}=-\frac{1}{\sqrt{-g}}.
 \label{eq:model-orientation}
\end{equation}
The minus sign in the second expression follows from the Lorentzian signature. These conventions fix the sign of the parity-odd contraction and must be retained when comparing electric--magnetic matrix entries. Reversing the orientation changes the sign of $\mathcal O_o$. The parameter $\alpha_o$ has dimension $L^4$, since $R$ has dimension $L^{-2}$ and $\mathcal O_o$ has dimension $L^{-6}$.

\subsection{Background and dimensionless variables}

Let $M_{\mathrm{ADM}}$ be the black-hole mass measured at infinity and define the length scale
\begin{equation}
 m=2GM_{\mathrm{ADM}}.
 \label{eq:model-mass-scale}
\end{equation}
The dimensionless variables and parameters are
\begin{equation}
 x=\frac r m,\qquad \tau=\frac t m,\qquad
 \varepsilon=m\omega,\qquad
 \eta=\frac{\alpha_o}{m^4},\qquad F(x)=1-\frac1x.
 \label{eq:model-scalings}
\end{equation}
Here $\omega$ is the frequency conjugate to the physical time $t$; $\varepsilon$ is its dimensionless counterpart. In particular,
\begin{equation}
 e^{-i\omega t}=e^{-i\varepsilon\tau},\qquad
 \partial_t=m^{-1}\partial_\tau,\qquad
 \partial_r=m^{-1}\partial_x.
 \label{eq:model-frequency-scaling}
\end{equation}
We retain terms through $O(\eta)$. On Schwarzschild, the metric variation of the odd interaction is a rotationally invariant symmetric rank-two pseudotensor. A rotationally invariant symmetric tensor on this background has only components on the $(t,r)$ orbit space and a term proportional to the sphere metric, all even under spatial parity. The odd field-equation correction therefore vanishes on Schwarzschild. In the angular coordinate $z=\cos\theta$, the background metric takes the form
\begin{align}
 \dd s^2=m^2\left[
 -F(x)\dd\tau^2+\frac{\dd x^2}{F(x)}
 +\frac{x^2}{1-z^2}\dd z^2
 +x^2(1-z^2)\dd\phi^2\right]
 \label{eq:model-schwarzschild}
\end{align}
through the retained coupling order. The horizon is at $x=1$, and the exterior has $x>1$. In these coordinates, the displayed metric has $\sqrt{-g}=m^4x^2$. The perturbation calculations use the dimensionless metric $\widehat g_{ab}=g_{ab}/m^2$, whose volume factor is $\sqrt{-\widehat g}=x^2$.

The constant rescaling also makes the coupling normalization explicit. Writing $\widehat R$ and $\widehat{\mathcal O}_o$ for curvatures constructed from $\widehat g$, one has $R=m^{-2}\widehat R$ and $\mathcal O_o=m^{-6}\widehat{\mathcal O}_o$. Hence, in dimensionless coordinates,
\begin{equation}
 S=\frac{m^2}{16\pi G}\int
 \dd\tau\,\dd x\,\dd z\,\dd\phi\,
 \sqrt{-\widehat g}\left[\widehat R+\eta\widehat{\mathcal O}_o\right].
 \label{eq:model-rescaled-action}
\end{equation}
This is the same bulk action as Eq.~\textcolor{blue}{~\eqref{eq:model-action}}, expressed in units of the Schwarzschild radius.

The dimensionless tortoise coordinate is
\begin{equation}
 Z=x+\log(x-1),\qquad
 \frac{\dd Z}{\dd x}=F^{-1},\qquad
 \partial_Z=F\partial_x.
 \label{eq:model-tortoise}
\end{equation}
An additive constant in $Z$ changes only the phase convention of the asymptotic waves. With the time dependence in Eq.~\textcolor{blue}{~\eqref{eq:model-frequency-scaling}}, the ingoing radial factor is $e^{-i\varepsilon Z}$. The analytic low-frequency calculation further assumes $\varepsilon\ll1$. The finite-frequency extension retains the same first coupling order and uses the unexpanded reduced equations over its specified numerical range. Coupling order and frequency order are treated separately: the calculation first retains the terms linear in $\eta$, then determines their leading behaviour as $\varepsilon\to0$.

\subsection[Degrees of freedom and EFT domain]{Degrees of freedom and EFT domain}
\label{sec:eft-domain}

{
The odd cubic term starts at third order in the metric perturbation about Minkowski spacetime, so the flat-space quadratic action is the Einstein--Hilbert action. On Schwarzschild, the nonzero background curvature allows quadratic terms of the form $\alpha_o\overline{\mathrm{Riem}}\,\delta\mathrm{Riem}\,\delta\mathrm{Riem}$, with the dual in the appropriate slot. These can generate higher derivatives in the unreduced linearized field equations. Section~\textcolor{blue}{\ref{sec:equations}} identifies the mixed third time derivatives in the harmonic action.

We treat Eq.~\textcolor{blue}{~\eqref{eq:model-action}} as an effective field theory (EFT) with the metric as the only relevant light field. At fixed frequency and multipole, we expand the solution and its scattering data about GR and evaluate the first-order higher-derivative source on the leading GR solution. The independent radiative data are those of the two GR tensor modes, which mix at nonzero coupling \textcolor{blue}{\cite{SimonOrderReduction, deRhamFrancfortZhang2020, CFHM}}. Section~\textcolor{blue}{\ref{sec:energy-normalization}} gives the kinetic Hessian on this branch.
}

For scale estimates, let $\mathcal R=(\overline R_{abcd}
\overline R^{abcd}/12)^{1/2}=m/r^3$ be the Schwarzschild curvature
scale and let $Q$ characterize the largest local inverse length
of the perturbation, including temporal, radial and angular
derivatives in a regular orthonormal frame. Background derivatives
also have to lie below the EFT cutoff, with $m^{-1}$ setting their
characteristic scale near the hole. Write
$\alpha_o=c_o/\Lambda^4$, where $\Lambda$ denotes the cutoff of the
assumed EFT and $c_o$ its dimensionless Wilson coefficient.
The coefficient scale $\Lambda_o=|\alpha_o|^{-1/4}$ coincides
parametrically with $\Lambda$ for $|c_o|\sim1$. A sufficient scale
hierarchy for the retained operator is
\begin{equation}
 \begin{gathered}
 \mathcal R^{1/2},\ m^{-1},\ Q\ll\Lambda,\\
 |\alpha_o|\mathcal R^2\ll1,\qquad
 |\alpha_o|\mathcal R Q^2\ll1 .
 \end{gathered}
 \label{eq:eft-local-conditions}
\end{equation}
The second line controls the coefficient-weighted curvature
correction and the possible four-derivative terms relative to the
characteristic Einstein two-derivative term. The corresponding
estimates are $|\eta|/x^6$ and $|\eta|(mQ)^2/x^3$. Terms
involving derivatives of the curvature are controlled by the
background variation scale in this hierarchy. The EFT interpretation
also assumes that omitted operators are subleading for the
calculation of interest.

Balancing a nondegenerate four-derivative term against the Einstein term would give a local breakdown scale of order
\begin{equation}
 Q_{\mathrm{bal}}(r)\sim
 (|\alpha_o|\mathcal R)^{-1/2}
 =\frac{x^{3/2}}{m\sqrt{|\eta|}}.
 \label{eq:eft-balance-scale}
\end{equation}
For $m\Lambda_o\gg1$, this scale is above $\Lambda_o$ throughout the exterior and thus above the cutoff for natural $c_o$. This estimate concerns the derivative expansion. The physical poles and kinetic signs of the unreduced equations would require their full constraint analysis.

For a partial wave the angular scale is
$k_\perp=\sqrt{\ell(\ell+1)}/r$. At infinity $Q$ includes
$|\omega|$, and at the future horizon the local conditions must be
applied to the regular ingoing solution in a freely falling frame.
For example, its leading radial phase is $-\omega v$ with
$v=t+mZ$. A radial observer falling from rest at infinity measures
the frequency associated with this phase as
$|\omega|/(1+\sqrt{m/r})$, which is finite at $r=m$.
The divergent static-observer frequency at the horizon does not
characterize this ingoing datum. The regular radial amplitudes and angular derivatives are also
subject to Eq.~\textcolor{blue}{~\eqref{eq:eft-local-conditions}}. For example, writing
the leading GR axial solution as $e^{-i\omega v}a_B(x)$, the
Regge--Wheeler equation of Appendix~\textcolor{blue}{\ref{app:multipoles}} gives
\begin{equation}
 \left.\frac{\partial_r a_B}{a_B}\right|_{r=m}
 = \frac{\ell(\ell+1)-3}{m(1-2i\varepsilon)} .
 \label{eq:eft-horizon-gradient}
\end{equation}
This follows by inserting $B=e^{-i\varepsilon Z}a_B$ into the
frequency-domain equation and taking $x\to1$ after dividing
by $F$. The regular amplitude can thus vary on a scale shorter
than $k_\perp^{-1}$ near the horizon. Frequency and angular
momentum alone are insufficient to certify radial control.

\subsection{Quadrupole channels and radiative flux}

The two master fields are the electric, or polar, Zerilli--Moncrief field $E$ and the magnetic, or axial, Cunningham--Price--Moncrief field $B$. We collect their Fourier amplitudes into
\begin{equation}
 \mathbf q(x)=\begin{pmatrix}E(x)\\ B(x)\end{pmatrix}.
 \label{eq:model-channel-vector}
\end{equation}
The quadrupole representation used in the metric reconstruction has angular functions
\begin{equation}
 P_2(z)=\frac{3z^2-1}{2},\qquad
 S(z)=(1-z^2)\frac{\dd P_2}{\dd z}=3z(1-z^2).
 \label{eq:model-harmonics}
\end{equation}
The two master fields are normalized to carry equal asymptotic radiative flux. In the GR limit, our axial convention obeys~\textcolor{blue}{\cite{MP}}
\begin{equation}
 \Psi_{\mathrm{RW}}=\frac12\partial_\tau B
 =-\frac{i\varepsilon}{2}B
 \label{eq:model-rw-normalization}
\end{equation}
for a Fourier mode. This frequency factor matters when converting between an axial Regge--Wheeler amplitude and the magnetic tidal amplitude used here.

At infinity, write the incoming and outgoing waves as
\begin{equation}
 \mathbf q\sim
 e^{-i\varepsilon Z}\mathbf A_{\mathrm{in}}
 +e^{+i\varepsilon Z}\mathbf A_{\mathrm{out}},
 \qquad
 \mathbf A_{\mathrm{in}}=
 \begin{pmatrix}A_E\\A_B\end{pmatrix}.
 \label{eq:model-asymptotic-waves}
\end{equation}
In the common current normalization derived in Sec.~\textcolor{blue}{\ref{sec:current}},
\begin{equation}
 j_\infty=\varepsilon\left(
 \mathbf A_{\mathrm{out}}^\dagger\mathbf A_{\mathrm{out}}
 -\mathbf A_{\mathrm{in}}^\dagger\mathbf A_{\mathrm{in}}\right).
 \label{eq:model-asymptotic-current}
\end{equation}
The magnitude of the incoming radial current is $\varepsilon(|A_E|^2+|A_B|^2)$. This common normalization, rather than a choice of master-field amplitude alone, defines the channel basis in which absorption is compared.

\subsection{Absorption matrix and its leading components}

Let $j_H$ denote the current carried into the horizon, which is negative with the convention of Eq.~\textcolor{blue}{~\eqref{eq:model-asymptotic-current}}. The absorbed fraction for nonzero incident amplitude is
\begin{equation}
 \Gamma(\mathbf A_{\mathrm{in}})
 =\frac{-j_H}{\varepsilon\,
      \mathbf A_{\mathrm{in}}^\dagger\mathbf A_{\mathrm{in}}}
 =\frac{\mathbf A_{\mathrm{in}}^\dagger
       \mathsf A_{\mathrm{abs}}\mathbf A_{\mathrm{in}}}
      {\mathbf A_{\mathrm{in}}^\dagger\mathbf A_{\mathrm{in}}}.
 \label{eq:model-absorption-definition}
\end{equation}
The Hermitian matrix $\mathsf A_{\mathrm{abs}}$ therefore has diagonal entries giving the pure-channel absorbed fractions and off-diagonal entries describing coherent interference. We use
\begin{equation}
 \mathsf I=\begin{pmatrix}1&0\\0&1\end{pmatrix},\qquad
 \sigma_x=\begin{pmatrix}0&1\\1&0\end{pmatrix}.
 \label{eq:model-channel-matrices}
\end{equation}
The superscript $[1]$ denotes the expression retained through first order in $\eta$, with frequency dependence unexpanded. For the quadrupole,
\begin{equation}
 \mathsf A_{\mathrm{abs}}^{[1]}=
 \frac{4\varepsilon^6}{225}
 \left[\mathsf I-72\eta\sigma_x+o(1)\right].
 \label{eq:main}
\end{equation}
Here and below, the little-$o$ remainder is taken coefficientwise at the retained coupling orders as $\varepsilon\to0^+$. The real mixed entry is therefore $-(32/25)\eta\varepsilon^6$ at leading order. Secs.~\textcolor{blue}{\ref{sec:current}} and \textcolor{blue}{\ref{sec:finite-structure}} derive the normalization and the full frequency-dependent interference.

\subsection{Tidal source--response normalization}

In the overlap region $1\ll x\ll\varepsilon^{-1}$, let the source vector $\mathbf a$ and response vector $\mathbf b$ multiply the growing and decaying branches,
\begin{equation}
 \mathbf q\sim\mathbf a\,x^3+\mathbf b\,x^{-2},\qquad
 \mathbf b=\mathcal F_2\mathbf a.
 \label{eq:model-near-zone-response}
\end{equation}
Subleading terms in each radial branch are understood. The matrix $\mathcal F_2$ maps the growing tidal amplitudes to the decaying amplitudes in this convention. Its dissipative part is
\begin{equation}
 \mathcal D_2=\frac{\mathcal F_2-\mathcal F_2^\dagger}{2i}.
 \label{eq:model-dissipative-definition}
\end{equation}
The leading branch Wronskian is
\begin{equation}
 x^3\partial_x(x^{-2})-x^{-2}\partial_x(x^3)=-5.
 \label{eq:model-branch-wronskian}
\end{equation}
At leading frequency order, this Wronskian fixes the tidal current,
\begin{equation}
 j=-5\operatorname{Im}(\mathbf a^\dagger\mathbf b)
   =-5\mathbf a^\dagger\mathcal D_2\mathbf a
 \label{eq:model-tidal-current}
\end{equation}
in the leading overlap problem. The matching in Sec.~\textcolor{blue}{\ref{sec:matching}} gives
\begin{equation}
 \mathcal D_2^{[1]}=
 \frac{\varepsilon}{5}\left[\mathsf I-72\eta\sigma_x+o(1)\right].
 \label{eq:D}
\end{equation}
The leading terms in $\mathsf A_{\mathrm{abs}}^{[1]}$ and $\mathcal D_2^{[1]}$ therefore differ by the factor $4\varepsilon^5/45$.

\section{Action and coupled master equations}\label{sec:equations}

The mixed action was derived directly from the metric perturbations
\begin{align}
 h_{\tau\tau}&=F aP_2,& h_{\tau x}&=bP_2,& h_{xx}&=cP_2/F,\label{eq:quadrupole-metric-ansatz}\\
 h_{zz}&=x^2dP_2/(1-z^2),&h_{\phi\phi}&=x^2(1-z^2)dP_2,\\
 h_{\tau\phi}&=uS,&h_{x\phi}&=vS.
\end{align}
The six amplitudes are initially arbitrary functions of $(\tau,x)$. No GR master equation is inserted into the four-dimensional Hessian. An efficient contraction uses independent antisymmetric pairs. If $U$ is the fully lowered curvature matrix, $M$ is its version with the second pair raised, and $\mathsf E_{ab,cd}$ is the alternating symbol on pairs, the parity-odd density in this orientation is
\begin{equation}
 \sqrt{-g}\,\mathcal O_o=-8\operatorname{tr}(M^2U\mathsf E).
\end{equation}
The integrated quadrupole mixed Hessian has 50 bilinear jet monomials. Its explicit expression and the derivation are included in the code package. Variation with respect to the axial metric fields is performed before imposing the GR constraints. A second route varies the reduced mixed vertex. Both give the same axial source. The polar GR reconstruction is also checked against an independent linearized four-dimensional Ricci tensor.

{
We can use the mixed quadratic variation based on
Eq.~\textcolor{blue}{~\eqref{eq:quadrupole-metric-ansatz}} to check the highest
time-derivative part of the unreduced action explicitly.
Define $X^I=(a,b,c,d,u,v)$ and let $\mathcal L^{(2)}_{\mathrm{unred}}$
be the angularly integrated quadratic Lagrangian density before imposing
the GR constraints. In the static Schwarzschild slicing, its acceleration
Hessian is
\begin{equation*}
 (\mathsf H_{\mathrm{acc}})_{IJ}=
 \frac{\partial^2\mathcal L^{(2)}_{\mathrm{unred}}}
 {\partial(\partial_\tau^2 X^I)\,
  \partial(\partial_\tau^2 X^J)}=0.
\end{equation*}
In a static orthonormal frame, split the antisymmetric index pairs
into $(0i)$ and $(ij)$. The background curvature is block diagonal
since $\overline R_{0ijk}=0$. Second time derivatives of the metric
perturbation enter the linearized curvature only through
$\delta R_{0i0j}$. Consequently, two acceleration insertions into
the parity-odd density yield a product of block-diagonal curvature
matrices. The alternating symbol $\mathsf E$ interchanges the two
pair sectors, so the trace vanishes. The Einstein--Hilbert term is
at most linear in accelerations before boundary terms are dropped.
This proves that $\mathsf H_{\mathrm{acc}}$ has rank zero on $x>1$,
already before angular integration.
}

{
At quadratic order, write such terms, after radial integration by
parts, as $\ddot{\mathbf y}^{\mathrm T}\mathsf B\dot{\mathbf y}$,
where dots denote $\partial_\tau$. The background is static, and
the Euler--Lagrange operator contributes
$(\mathsf B-\mathsf B^\dagger)\partial_\tau^3\mathbf y$.
Here the formal adjoint includes radial integrations by parts with
the measure $\dd x$ after absorbing the volume factor into
$\mathsf B$. The term involving the self-adjoint part of the block is a time boundary term after radial integration. We
evaluate the full block at this time-derivative order for the
harmonic ansatz in Eq.~\textcolor{blue}{~\eqref{eq:quadrupole-metric-ansatz}}.

For this calculation let $P=P_\ell(\cos\theta)$,
$L=\ell(\ell+1)$ and $N=\sqrt F$. The ansatz extends to
$\ell\geq2$ by replacing $P_2$ and $S$ by $P_\ell$ and
$(1-z^2)\partial_z P_\ell$. In the dimensionless static
orthonormal frame oriented along $(\tau,x,z,\phi)$, the
perturbed spatial metric has
\begin{align}
 \widehat h_{\hat1\hat1}&=cP,&
 \widehat h_{\hat2\hat2}=\widehat h_{\hat3\hat3}&=dP,&
 \widehat h_{\hat1\hat3}&=-\frac{\sqrt F}{x}vP_{,\theta}.
 \label{eq:mixed-orthonormal-metric}
\end{align}
The background extrinsic curvature vanishes. Denote the velocity
part of its perturbation by $K_{ij}^{(t)}=\dot{\widehat h}_{ij}/(2N)$,
with the convention $K_{ij}=(\partial_\tau\gamma_{ij}
-\mathcal L_{\boldsymbol\beta}\gamma_{ij})/(2N)$, where
$\gamma_{ij}$ is the spatial metric and $\boldsymbol\beta$ the
shift. The acceleration and velocity parts of the linearized
curvature are then
\begin{align}
 A_{ij}
 &=\delta\widehat R_{\hat0\hat i\hat0\hat j}\big|_{\ddot{\widehat h}}
 =-\frac{\ddot{\widehat h}_{ij}}{2N^2},\nonumber\\
 J_{i,jk}
 &=\delta\widehat R_{\hat0\hat i\hat j\hat k}\big|_{\dot{\widehat h}}
 =D_k K_{ij}^{(t)}-D_j K_{ik}^{(t)},
 \label{eq:unreduced-cv-codazzi}
\end{align}
where $D$ is the spatial covariant derivative in the background
orthonormal frame. The purely spatial curvature has no linear
velocity term because the background extrinsic curvature is zero.
Lapse and shift perturbations supply no acceleration. The time
derivative of the shift in the electric curvature lies in the
same pair block as $A$ and therefore gives zero when paired with an
acceleration in the parity-odd contraction. The magnetic curvature
contains spatial derivatives of the shift, without its time
derivative. Terms from the second variation of a single curvature,
from the metric contractions and from the Einstein--Hilbert action
carry at most two time derivatives in total. Thus $A$ and $J$
supply the entire three-time-derivative block for this ansatz.

The curvature contraction can be evaluated using
$(01,02,03,12,13,23)$ as the pair order. The background is
$U_0=e\,\operatorname{diag}(-2,1,1,-1,-1,2)$ with
$e=1/(2x^3)$. Define
$\mathsf D=\operatorname{diag}(-1,-1,-1,1,1,1)$ so that
$M=U\mathsf D$. In this pair order
$\mathsf E_{01,23}=+1$, $\mathsf E_{02,13}=-1$ and
$\mathsf E_{03,12}=+1$, with the transposed entries equal.
Inserting $U_0$, the electric matrix $U_A$ and the magnetic
matrix $U_J$ into
$-8\,\operatorname{tr}(U\mathsf D U\mathsf D U\mathsf E)$
and summing the six placements gives
\begin{align}
 \widehat{\mathcal O}_o^{(2)}\big|_{\ddot{\widehat h}\dot{\widehat h}}
 =48e\big[&
 2A_cJ_{1,23}+A_d(J_{2,13}-J_{3,12})
 +A_vJ_{3,23}\big].
 \label{eq:mixed-cubic-trace}
\end{align}
Here $A_c=A_{11}$, $A_d=A_{22}=A_{33}$ and $A_v=A_{13}$.
This expression uses the full linearized curvatures in the
indicated entries, including the angular connection in $J$.

For example, with $k=K_{13}^{(t)}$ and
$g=K_{22}^{(t)}=K_{33}^{(t)}$, the frame derivative along $z$
is $D_{\hat2}$ with directional part $-x^{-1}\partial_\theta$.
The connection in the $\phi$ direction gives
$(D_3 K^{(t)})_{12}=(\cot\theta/x)k$ in the axial sector.
Consequently,
\begin{align}
 J_{1,23}\big|_{\dot v}
 &=\frac{1}{x}(\partial_\theta+\cot\theta)k
 =\frac{\sqrt F\,L}{2Nx^2}P\dot v,\nonumber\\
 (J_{2,13}-J_{3,12})\big|_{\dot v}
 &=J_{1,23}\big|_{\dot v},\nonumber\\
 J_{3,23}\big|_{\dot c,\dot d}
 &=\frac{1}{x}\partial_\theta g
 =\frac{1}{2Nx}P_{,\theta}\dot d .
 \label{eq:mixed-codazzi-projections}
\end{align}
The second line follows from the cyclic curvature identity.
The equal angular diagonal components of $K^{(t)}$ cancel in
$(D_3 K^{(t)})_{32}$, and $K_{11}^{(t)}$ enters neither
$(D_3 K^{(t)})_{32}$ nor $(D_2 K^{(t)})_{33}$.
This accounts for the vanishing coefficient of $\ddot v\dot c$
and the nonzero reverse coefficient of $\ddot v\dot d$.

Using $\int P^2\,\dd\Omega=4\pi/(2\ell+1)$,
$\int P_{,\theta}^2\,\dd\Omega=L\int P^2\,\dd\Omega$ and the
volume factor $x^2$, we obtain the following terms in the
angularly integrated Lagrangian density:
\begin{align}
 \mathcal L^{(2)}_{3t}
 &=-\mathcal C_\ell
 \left(\ddot c\,\dot v+\tfrac12\ddot d\,\dot v
                  -\tfrac12\ddot v\,\dot d\right),\nonumber\\
 \mathcal C_\ell(x)
 &=\frac{m^2}{16\pi G}\,\frac{48\pi\eta\,L}
                              {(2\ell+1)F(x)x^3}.
 \label{eq:unreduced-cv-third-time}
\end{align}
For $\ell=2$, $\mathcal C_2=(m^2/16\pi G)
288\pi\eta/(5Fx^3)$. The same block follows by extracting the terms of total time-derivative order three from the angularly integrated quadratic vertex in the accompanying code. The two terms involving $d$ add after
time integration by parts, so the bulk term is
$-\mathcal C_\ell\partial_\tau^2(c+d)\,\dot v$.
In the order $\mathbf y=(c,d,v)^{\mathrm T}$,
\begin{align}
 \left.\frac{\delta S^{(2)}}{\delta\mathbf y}\right|_{\partial_\tau^3}
 &=\mathcal C_\ell
   \begin{pmatrix}0&0&-1\\0&0&-1\\1&1&0\end{pmatrix}
   \partial_\tau^3\mathbf y .
 \label{eq:mixed-third-time-matrix}
\end{align}
The remaining rows and columns in the six-amplitude ansatz
vanish at this time-derivative order. At nonzero coupling and
finite $x>1$, this block has rank two. Its null direction is
proportional to $(1,-1,0)^{\mathrm T}$.

The antisymmetric third-time-derivative coefficient also appears in the primary constraint algebra. To see the
consequence, introduce independent $V_i=\dot y_i$ and enforce
these relations with multipliers. The highest-derivative term
is $\dot{\mathbf V}^{\mathrm T}\mathsf B\mathbf V$. The momenta
$P_{V_i}$ give the primary constraints
$\Phi_i=P_{V_i}-(\mathsf B\mathbf V)_i$. Their mutual Poisson
bracket is $(\mathsf B^{\mathrm T}-\mathsf B)_{ij}\delta(x-x')$
in the representation of Eq.~\textcolor{blue}{~\eqref{eq:unreduced-cv-third-time}}. Terms linear in acceleration with no velocity dependence can shift $\Phi_i$ by functions of the original coordinates and their spatial derivatives. They leave this mutual bracket unchanged. The two non-null directions therefore form a second-class pair
within this block. In the consistency conditions for these
two constraints, the invertible subblock can fix two multipliers
instead of providing two independent secondary constraints.
This is the mechanism by which acceleration-linear terms can
leave an extra canonical pair in an unconstrained theory
\textcolor{blue}{\cite{MotohashiSuyama2015}}. For the metric theory, the null
direction, the lapse and shift equations, and the equations
associated with the gauge conditions must also be followed.
The rank calculated here gives the mixed primary bracket in
the displayed ansatz. The physical mode count and kinetic signs
of the unreduced system require the complete constraint algebra.

The mixing is sourced by the background tidal curvature and
the angular curl of the perturbed extrinsic curvature. It
couples polar and axial metric amplitudes even on a nonrotating
background and vanishes in the flat-background limit. In the exterior static orthonormal frame, the displayed block contributes at order
$|\alpha_o|\mathcal R\,k_\perp|\omega_{\mathrm{loc}}|^3$, where
$k_\perp=\sqrt L/r$ and $\omega_{\mathrm{loc}}$ is the local frequency.
Relative to a regular Einstein kinetic term of order
$\omega_{\mathrm{loc}}^2$, the resulting estimate is
$|\alpha_o|\mathcal R k_\perp|\omega_{\mathrm{loc}}|$.
It is small under Eq.~\textcolor{blue}{~\eqref{eq:eft-local-conditions}}.
This comparison estimates the correction to a regular kinetic
term. A physical pole or its residue would require reduction
of the full unreduced system. The factor $1/F$ in
Eq.~\textcolor{blue}{~\eqref{eq:unreduced-cv-third-time}} uses Schwarzschild time
and the coordinate amplitudes in
Eq.~\textcolor{blue}{~\eqref{eq:quadrupole-metric-ansatz}}. Local power counting
uses orthonormal derivatives and amplitudes.

In the scattering calculation, write
$h=h^{(0)}+\eta h^{(1)}+O(\eta^2)$. If $\mathcal{E}_{\mathrm{GR}}$
is the linearized Einstein operator and $\mathcal{E}_o$ is
the linearized cubic correction with the factor $\eta$
removed, the successive equations are
\begin{align}
 \mathcal{E}_{\mathrm{GR}}h^{(0)}&=0,&
 \mathcal{E}_{\mathrm{GR}}h^{(1)}&=-\mathcal{E}_o h^{(0)} .
 \label{eq:mixed-order-reduction}
\end{align}
Thus the two cross-parity third derivatives in
Eq.~\textcolor{blue}{~\eqref{eq:mixed-third-time-matrix}} enter the source
computed from $h^{(0)}$ and its GR constraints. For a Fourier
mode they carry the specified factor $(-i\varepsilon)^3$.
At first order, the homogeneous operator and the independent
scattering data are the GR ones. The cubic interaction
changes the mixing and the absorption of those two modes.
}

Put $\mathbf q=(E,B)^T$ and $\partial_Z=F\partial_x$. The
order-reduced coupled system through $O(\eta)$ is
\begin{equation}\label{eq:wave}
 [\partial_Z^2+\varepsilon^2-\mathsf V]\mathbf q
 =\eta[\mathsf C\mathbf q+\mathsf W\partial_Z\mathbf q],\qquad
 \mathsf V=\diag(V_E,V_B),
\end{equation}
where
\begin{equation}
 V_E=F\frac{96x^3+48x^2+36x+9}{x^3(4x+3)^2},\qquad
 V_B=F\left(\frac6{x^2}-\frac3{x^3}\right).
\end{equation}
At fixed $\ell$ the two parities are $(-1)^\ell$ and $(-1)^{\ell+1}$. Parity reverses the sign of the odd interaction, so its first variation of the linear wave operator has only off-diagonal entries in the parity basis:
\begin{align}
 C_{EB}&=-\frac{144(x-1)}{x^{10}(4x+3)^2}
 [3x^4(4x+3)^2\varepsilon^2-812x^3+748x^2+387x-225],\\
 C_{BE}&=-\frac{216(x-1)}{x^{10}(4x+3)^2}
 [2x^4(4x+3)^2\varepsilon^2+56x^3-68x^2-25x-12],\\
 W_{EB}&=-\frac{1008(x-1)(44x^2+12x-9)}{x^8(4x+3)^2},\\
 W_{BE}&=-\frac{144(x-1)(13x-6)}{x^8(4x+3)}.
\end{align}

{We use these coefficients in the order-reduced field basis throughout the calculation. Each coupling vanishes at the horizon proportionally to $F$ and decreases at large radius.}

The GR reconstructions used inside the first-order source terms are
\begin{align}
 K&=k(x)E+F\partial_x E,\qquad k(x)=\frac{6x^2+3x+3/2}{x^2(2x+3/2)},\\
 H&=x\partial_xK+\frac{4+3/x}{2F}\left(\frac{3E}{x}-K\right),\qquad a=c=H,\quad d=K,\\
 b&=\partial_\tau\left[\frac{2x^2-3x-3/4}{(x-1)(2x+3/2)}E+x\partial_xE\right],\\
 u&=\frac F2(B+x\partial_xB),\qquad v=\frac{x}{2F}\partial_\tau B.
\end{align}
These leading reconstructions are sufficient for evaluating a term already proportional to $\eta$. Reconstruction of the physical metric at order $\eta$ additionally contains direct constraint corrections, as illustrated by the static benchmark below.

\section{Energy flux and leading absorption}\label{sec:current}

Define
\begin{align}
 \mathsf M&=\mathsf I+\eta g\sigma_x,&
 g&=-\frac{108(10x-3)}{x^6(4x+3)},\\
 \mathsf H&=\begin{pmatrix}0&h\\-h&0\end{pmatrix},&
 h&=\frac{36(x-1)(256x^2+69x-45)}{x^8(4x+3)^2}.
\end{align}
The current
\begin{equation}\label{eq:current}
 j=\operatorname{Im}\left[\mathbf q^\dagger\mathsf M\partial_Z\mathbf q
 +\eta\mathbf q^\dagger\mathsf H\mathbf q\right]
\end{equation}
is conserved through the retained order. The following exact identities verify this statement:
\begin{align}
 \partial_Z g&=-\tfrac12(W_{EB}+W_{BE}),\qquad h=-\tfrac14(W_{EB}-W_{BE}),\\
 C_{EB}-C_{BE}+g(V_B-V_E)+2\partial_Zh&=0.
\end{align}
At infinity $g,h\to0$, so the current has the standard radiative normalization. At the horizon $g(1)=-108$, $h(1)=0$. An ingoing amplitude $\mathbf a_H$ therefore has
\begin{equation}
 j_H=-\varepsilon\mathbf a_H^\dagger\mathsf M_H\mathbf a_H,
 \qquad \mathsf M_H=\mathsf I-108\eta\sigma_x.
\end{equation}
The flux in these variables uses the full matrix $\mathsf M_H$. In Sec.~\textcolor{blue}{\ref{sec:invariance}} we diagonalize it by a change of fields and recover the same absorbed fraction.

\subsection{From the radial current to physical power}\label{sec:energy-normalization}
The real axisymmetric harmonic used in the reduction is $P_2=\sqrt{4\pi/5}\,Y_{20}$. Restoring the length scale $m$ gives $m\sqrt{4\pi/5}\,E$ for the Zerilli--Moncrief amplitude and $\pm m\sqrt{4\pi/5}\,B$ for the Cunningham--Price--Moncrief amplitude. The axial harmonic fixes the latter sign. In these physical amplitudes the radiative energy flux is~\textcolor{blue}{\cite{MP}}
\begin{equation}
 \left\langle\frac{\dd E}{\dd t}\right\rangle_\infty
 =\frac{1}{64\pi G}\frac{(\ell+2)!}{(\ell-2)!}
 \left\langle |\dot\Psi_{\mathrm{even}}|^2+|\dot\Psi_{\mathrm{odd}}|^2\right\rangle.
\end{equation}
For the real part of a complex Fourier mode, the squared amplitude averages to one half of its complex modulus squared. The incident and reflected powers for the quadrupolar $P_2$ mode are then
\begin{equation}
 \mathcal P_{\mathrm{in}}=\frac{3}{20G}\varepsilon^2
 \mathbf A_{\mathrm{in}}^\dagger\mathbf A_{\mathrm{in}},\qquad
 \mathcal P_{\mathrm{out}}=\frac{3}{20G}\varepsilon^2
 \mathbf A_{\mathrm{out}}^\dagger\mathbf A_{\mathrm{out}}.
 \label{eq:absolute-boundary-power}
\end{equation}
The overall factor for one real $P_2$ harmonic cancels from the ratio of absorbed to incident power.

A direct Noether calculation can be made in a local real-field representative of the retained quadratic action. Let $\mathbf u(\tau,Z)=\operatorname{Re}[\mathbf q(Z)e^{-i\varepsilon\tau}]$, set $\mathcal K_2=3m^2/(20G)$, and define
\begin{align}
 S_{\mathrm{red}}^{(2)}=\mathcal K_2\int\dd\tau\,\dd Z\,
 \big[&\dot{\mathbf u}^{\mathrm T}\mathsf K_t\dot{\mathbf u}
 -\mathbf u_Z^{\mathrm T}\mathsf M\mathbf u_Z
 -2\eta\mathbf u_Z^{\mathrm T}\mathsf H\mathbf u
 -\mathbf u^{\mathrm T}\mathsf P\mathbf u\big],\nonumber\\
 \mathsf K_t&=\mathsf I+\eta t_1\sigma_x,\qquad
 \mathsf P=\mathsf V+\eta p_1\sigma_x,
 \label{eq:local-real-action}
\end{align}
where $\mathsf V=\operatorname{diag}(V_E,V_B)$, dots mean $\partial_\tau$, and
\begin{align}
 t_1&=\frac{108(16x^2-14x-9)}{x^6(4x+3)},\nonumber\\
 p_1&=\frac{36(x-1)(2944x^4-2096x^3-6294x^2+198x+1377)}{x^{10}(4x+3)^3}.
 \label{eq:local-real-action-coefficients}
\end{align}
{
For the quadrupole, the time-kinetic Hessian of the real
order-reduced Lagrangian density is
\begin{equation*}
 (\mathsf H_{\mathrm{kin}})_{AB}=
 \frac{\partial^2\mathcal L^{(2)}_{\mathrm{red}}}
 {\partial\dot u_A\,\partial\dot u_B}
 =2\mathcal K_2
 \begin{pmatrix}1&\eta t_1\\ \eta t_1&1\end{pmatrix}.
\end{equation*}
The two gauge-invariant master fields have conjugate momenta
$2\mathcal K_2\mathsf K_t\dot{\mathbf u}$. The normalized kinetic
eigenvalues are $1\pm\eta t_1$, with local kinetic eigenvectors
$(u_E\pm u_B)/\sqrt2$.

At fixed $\ell\geq2$, multiply the coupled master equation by
$\mathsf I+\eta g_\ell\sigma_x$ from Appendix~\textcolor{blue}{\ref{app:multipoles}}
and collect the terms proportional to $\varepsilon^2$ through
first order in $\eta$. Both off-diagonal coefficients of
$\varepsilon^2$ in $\mathsf C$ are $-432(x-1)/x^6$. In units of
the positive GR Hessian normalization, this gives
\begin{equation*}
 \begin{gathered}
 \mathsf K_{t,\ell}=\mathsf I+\eta t_\ell\sigma_x,\qquad
 n=\frac{\ell(\ell+1)-2}{2},\\
 t_\ell=\frac{108}{x^6}
 \left[-1+(x-1)\left(4-\frac{6}{2nx+3}\right)\right].
 \end{gathered}
\end{equation*}
Here $t_\ell=g_\ell+432(x-1)/x^6$. At $\ell=2$ this reproduces
$t_1$ in Eq.~\textcolor{blue}{~\eqref{eq:local-real-action-coefficients}}. Since
$2nx+3\geq7$ for $x\geq1$ and $\ell\geq2$, the expression in
square brackets lies between $-1$ and $-1+4(x-1)$. The inequality
$x^6\geq1+6(x-1)$ then gives $|t_\ell|\leq108$ throughout the
exterior. { The minimum eigenvalue of the
linearized Hessian over the exterior, including the horizon limit, is
$1-108|\eta|$. Positivity of this matrix requires $108|\eta|<1$.
For perturbative control of the kinetic correction we impose the
stronger hierarchy $108|\eta|\ll1$.} The reduced kinetic Hessian has rank two. The two
master fields supply two canonical pairs with positive kinetic
energy per real radiative harmonic, with no independent scalar or
vector mode on the branch connected to GR.
}

We normalize the mixed vertex by the GR master coefficient $12\pi/5$, after factoring out $m^2/(16\pi G)$. Set $\mathsf N=\mathsf P-\varepsilon^2\mathsf K_t$. Varying the real action and inserting the Fourier mode gives
\begin{equation}
 \mathsf M\mathbf q_{ZZ}+(\partial_Z\mathsf M+2\eta\mathsf H)\mathbf q_Z
 +(\eta\partial_Z\mathsf H-\mathsf N)\mathbf q=0.
 \label{eq:local-action-euler}
\end{equation}
Substitution of the rational coefficients gives
\begin{align}
 \mathsf W&=-\partial_Zg\,\sigma_x-2\mathsf H,\nonumber\\
 \mathsf N&=\mathsf V-\varepsilon^2\mathsf I
 +\eta\big[g\sigma_x(\mathsf V-\varepsilon^2\mathsf I)
 +\mathsf C+\partial_Z\mathsf H\big].
 \label{eq:local-action-identities}
\end{align}
The bracket in Eq.~\textcolor{blue}{~\eqref{eq:local-action-identities}} reduces to the symmetric matrix $(p_1-\varepsilon^2t_1)\sigma_x$. Left multiplication of Eq.~\textcolor{blue}{~\eqref{eq:local-action-euler}} by $\mathsf M^{-1}$ recovers the coupled master equation through $O(\eta)$.

Time translation in $\tau$ gives the outward Noether flux
\begin{equation}
 \mathcal F_Z=-2\mathcal K_2\dot{\mathbf u}^{\mathrm T}
 (\mathsf M\mathbf u_Z+\eta\mathsf H\mathbf u).
\end{equation}
Averaging the real mode gives $\langle\dot{\mathbf u}^{\mathrm T}\mathsf M\mathbf u_Z\rangle=-(\varepsilon/2)\operatorname{Im}(\mathbf q^\dagger\mathsf M\mathbf q_Z)$. The $\mathsf H$ term carries the same factor, so $\langle\mathcal F_Z\rangle=\mathcal K_2\varepsilon j$. The conversion $t=m\tau$ supplies $m^{-2}$ when this flux is expressed as physical power:
\begin{equation}
 \mathcal P_{\mathrm{radial}}=\frac{3}{20G}\varepsilon j,
 \qquad
 \mathcal P_{\mathrm{abs}}=-\frac{3}{20G}\varepsilon j_H.
 \label{eq:absolute-noether-power}
\end{equation}
An independent integration by parts of the reduced mixed vertex gives the same boundary current, with coefficients $g$ and $h$ and the horizon mixing coefficient $-108$.

Equation~\textcolor{blue}{\eqref{eq:local-real-action}} is a representative of the perturbatively reduced master theory, not the unreduced higher-derivative bulk action. The identification uses the stated constraint elimination and regular order reduction. Local total derivatives change the canonical current by an improvement; their radial contribution is a time derivative or an integrated angular divergence and vanishes for the periodic, angularly integrated flux used here. Terms proportional to the GR equations are accounted for by the order-reduction field redefinition. The reduced action, its boundary concomitant and the radiative metric normalization are mutually consistent. We do not claim an additional component-by-component calculation of the covariant cubic Noether charge before reduction.

\subsection{Static transfer and leading absorption}

The horizon-normalized GR static solutions are
\begin{equation}
 p_E=\frac{x(4x^3+6x^2-3)}{4x+3},\qquad p_B=x^3.
\end{equation}
Both have value one at $x=1$ and a unit growing coefficient at infinity. The off-diagonal solutions with zero horizon amplitude are
\begin{align}
 X_{BE}&=\frac{24(x-1)(x^3-x+3)(x^3+x^2+2x-1)}{x^4},\\
 X_{EB}&=-\frac{12(x-1)(20x^6+50x^5+50x^4+35x^3+35x^2-13x-9)}{x^3(4x+3)}.
\end{align}
Their growing coefficients are $24$ and $-60$, respectively. Thus, the matrix taking horizon amplitudes to the leading growing fields is
\begin{equation}
 \mathsf T=\mathsf I+\eta\begin{pmatrix}0&-60\\24&0\end{pmatrix}.
\end{equation}
The matching calculation below gives
\begin{equation}
 \mathsf A_{\mathrm{abs}}^{[1]}=\frac{4\varepsilon^6}{225}\left[
 \mathsf T^{-\dagger}\mathsf M_H\mathsf T^{-1}+o(1)\right].\label{eq:absorptionmatching}
\end{equation}
Consequently, the mixed coefficient is $-108-(-60+24)=-72$. All matrix products in this argument are expanded only through first order in $\eta$.

\subsection{Matching to unit-flux incoming waves}\label{sec:matching}
The overlap region is $1\ll x\ll\varepsilon^{-1}$. Let $\mathbf a$ and $\mathbf b$ denote the leading growing and decaying coefficients, respectively, so that $\mathbf q\sim\mathbf a x^3+\mathbf b x^{-2}$ with the subleading terms of each branch understood. At leading order in frequency, $\mathbf a=\mathsf T\mathbf a_H$.

Put $\zeta=\varepsilon x$. In the far-zone scaling limit at fixed $\zeta$, both GR potentials reduce to the centrifugal term $6/x^2$. The higher-curvature mixing falls faster and does not change the leading outer equation,
\begin{equation}
 \frac{d^2\mathbf q}{d\zeta^2}+\left(1-\frac6{\zeta^2}\right)\mathbf q=0.
\end{equation}
Its two Riccati--Bessel solutions are
\begin{align}
 \widehat j_2(\zeta)&=\left(\frac3{\zeta^2}-1\right)\sin\zeta-\frac3\zeta\cos\zeta,\\
 \widehat y_2(\zeta)&=-\left(\frac3{\zeta^2}-1\right)\cos\zeta-\frac3\zeta\sin\zeta.
\end{align}
Their small-argument limits are $\widehat j_2\sim\zeta^3/15$ and $\widehat y_2\sim-3/\zeta^2$. Matching the coefficients gives
\begin{equation}\label{eq:outermatch}
 \mathbf q=\frac{15}{\varepsilon^3}\mathbf a\widehat j_2(\zeta)
 -\frac{\varepsilon^2}{3}\mathbf b\widehat y_2(\zeta)
\end{equation}
in the leading outer problem. At large $\zeta$, $\widehat j_2\sim-\sin\zeta$ and $\widehat y_2\sim\cos\zeta$, and therefore the incoming and outgoing amplitudes are
\begin{align}
 \mathbf A_{\mathrm{in}}&=\frac{15}{2i\varepsilon^3}\mathbf a-\frac{\varepsilon^2}{6}\mathbf b,\\
 \mathbf A_{\mathrm{out}}&=-\frac{15}{2i\varepsilon^3}\mathbf a-\frac{\varepsilon^2}{6}\mathbf b.
\end{align}
These two expressions refer to Eq.~\textcolor{blue}{~\eqref{eq:outermatch}}; Schwarzschild tail corrections, including the logarithmic asymptotic phases, enter beyond the leading normalization. The exact asymptotic waves are normalized with $e^{\mp i\varepsilon Z}$ and have currents $\mp\varepsilon$ per unit squared amplitude.

In particular, the leading relation is $\mathbf a=(2i\varepsilon^3/15)\mathbf A_{\mathrm{in}}$, with corrections tending to zero relative to it as $\varepsilon\to0$. Substituting $\mathbf a_H=\mathsf T^{-1}\mathbf a$ into the horizon current gives
\begin{equation}
 -\frac{j_H^{[1]}}{\varepsilon}
 =\frac{4\varepsilon^6}{225}\Big[
 \mathbf A_{\mathrm{in}}^\dagger
 \mathsf T^{-\dagger}\mathsf M_H\mathsf T^{-1}\mathbf A_{\mathrm{in}}
 +o(1)\lVert\mathbf A_{\mathrm{in}}\rVert^2\Big],
\end{equation}
which proves Eq.~\textcolor{blue}{~\eqref{eq:absorptionmatching}}. {The matching establishes the leading low-frequency term; throughout, we retain only the contribution linear in $\eta$.}

The source--response flux normalization can be checked in the same calculation. The Riccati--Bessel Wronskian is $\widehat j_2\widehat y_2'-\widehat j_2'\widehat y_2=1$, and the current of Eq.~\textcolor{blue}{~\eqref{eq:outermatch}} is
\begin{equation}
 j=\varepsilon(\lVert\mathbf A_{\mathrm{out}}\rVert^2-\lVert\mathbf A_{\mathrm{in}}\rVert^2)
 =-5\operatorname{Im}(\mathbf a^\dagger\mathbf b).
\end{equation}
The same factor follows from the Wronskian of the near-zone branches $x^3$ and $x^{-2}$. The extra current terms vanish at large $x$: $g=O(x^{-6})$ and $h=O(x^{-7})$ make their growing-branch contributions $O(x^{-1})$. Thus, for $\mathbf b=\mathcal F_2\mathbf a$, $j=-5\mathbf a^\dagger\mathcal D_2\mathbf a$ and $\mathcal D_2^{[1]}=(\varepsilon/5)[\mathsf T^{-\dagger}\mathsf M_H\mathsf T^{-1}+o(1)]$. This also supplies the explicit normalization used in Eq.~\textcolor{blue}{\eqref{eq:D}}.

\section{Static curvature benchmark}\label{sec:static}

For a pure electric applied tide, $E=p_E$, the induced axial master field with no applied magnetic growing term is
\begin{equation}
 B=\eta\left(\frac{144}{x^2}-\frac{240}{x^3}+\frac{72}{x^4}\right).
\end{equation}
Reconstruction includes the direct coupling correction to the metric constraints, rather than just the GR field-to-metric map. The resulting stationary axial amplitude is
\begin{equation}
 u=-\frac{24\eta(x-1)(3x-1)}{x^4}.
\end{equation}
It has a finite ingoing metric reconstruction at the horizon. The applied polar metric has $H_0=H_2=6x(x-1)$ and $K=3(2x^2-1)$.

An independent curvature calculation uses the background tetrad
\begin{equation}
n^a=(1,-F,0,0)/2,\qquad
\bar m^a=\frac{(0,0,\sqrt{1-z^2},-i/\sqrt{1-z^2})}{\sqrt2 x}.
\end{equation}
It gives
\begin{align}
 \frac{m^2\delta\Psi_4^E}{1-z^2}&=\frac{9(x-1)^2}{4x^2},\\
 \frac{m^2\delta\Psi_4^B}{1-z^2}&=-\frac{27i\eta(x-1)^2(2x-1)}{x^8}.
\end{align}
The large-radius induced-curvature coefficient relative to the applied electric tide is $-24i\eta$ in $x$ units. Its conversion to a real magnetic response requires the curvature of a unit magnetic tide in the \emph{same} master-field basis. For $B=p_B=x^3$, the GR reconstruction gives $u_B=2x^2(x-1)$ and
\begin{equation}
 \frac{m^2\delta\Psi_4^{B,\mathrm{unit}}}{1-z^2}
 =-i\frac{9(x-1)^2}{4x^2}.
 \label{eq:static-unit-magnetic-phase}
\end{equation}
The unit magnetic-to-electric curvature ratio is therefore $-i$. The GR decaying branches have the same relative phase: their leading curvature coefficients for unit $x^{-2}$ master amplitudes are $3/8$ and $-3i/8$, respectively. In the static Love normalization of Ref.~\textcolor{blue}{\cite{CanoLove}}, the response calibrated to our master fields is
\begin{equation}
 k_{2,\mathrm{proj}}^{\mathrm{mix}}
 =\frac{-24i\eta}{-i}\frac{1}{2(1/2)^5}
 =+384\eta=+24\frac{\alpha_o}{(GM)^4}.
 \label{eq:static-calibrated-project}
\end{equation}
Reciprocity of the real quadratic action, with the common electric and magnetic source normalization, gives the symmetric static matrix $\mathsf K_{2,\mathrm{proj}}^{[1]}=384\eta\sigma_x$. The GR static Love matrix vanishes.

The often-quoted coefficient $-24\lambda_{\mathrm{odd}}/(GM)^4$ in Ref.~\textcolor{blue}{\cite{CanoLove}} uses the conventions of that calculation. A signed comparison must convert the magnetic basis and odd-coupling orientation together. Their combined sign is fixed by this static benchmark. Dividing the induced curvature by $+i$, without first reconstructing the unit magnetic tide, would instead give an uncalibrated $-384\eta$ readout and must not be identified with Eq.~\textcolor{blue}{~\eqref{eq:static-calibrated-project}}. The static result remains a known benchmark; the calibration is used below only to align signs between two derivations.

\section{Independent Teukolsky check and sign calibration}\label{sec:teukolsky-check}
An independent calculation starts from the published spherical modified Teukolsky potential~\textcolor{blue}{\cite{CanoLove}}, including its factor $1/\Delta$ relative to the accompanying notebook, where $\Delta=x(x-1)$. Denote its dimensionless odd coupling by $\eta_T$, keeping its convention distinct from $\eta$ until the static calibration is made. The consistent quadrupole branches satisfy $q^2+i\varepsilon q/2+1=0$ and approach $q=\sigma i$, $\sigma=\pm1$, as $\varepsilon\to0$.

A conserved Hermitian radial current is constructed directly from this equation. It does not use the coupled equations or transfer matrix of the preceding sections. On the branch approaching $q=+i$, write $J=J_0+\eta_TJ_1/\sqrt{16+\varepsilon^2}$. The incoming and horizon coefficients are
\begin{align}
 J_{\mathrm{in},0}&=-2\varepsilon,& J_{\mathrm{in},1}&=0,\nonumber\\
 J_{H,0}&=-\frac{(\varepsilon^2+1)(4\varepsilon^2+1)}{2\varepsilon^3},\nonumber\\
 J_{H,1}&=\frac{(\varepsilon^2+1)(4\varepsilon^2+1)(21953\varepsilon^2-4752)}{75\varepsilon^3}.
\end{align}
The horizon-normalized static solution has relative correction
\begin{equation}
 f_0(x)=\frac{72}{25}\left(\frac6x+\frac1{x^2}-7\right),
 \qquad f_0(\infty)=-\frac{504}{25}.
\end{equation}
The leading relative current ratio is consequently
\begin{equation}
 \lim_{\varepsilon\to0}\frac{J_{H,1}}{\sqrt{16+\varepsilon^2}J_{H,0}}
 -2f_0(\infty)=\frac{792}{25}+\frac{1008}{25}=72.
 \label{eq:teuk-current-coefficient}
\end{equation}
The opposite polarization reverses this coefficient.

The physical flux-ratio interpretation uses a boundary uniqueness argument. At generic positive real frequency, let $M$ map the two horizon wave amplitudes to the two infinity amplitudes for one physical polarization branch. Any conserved Hermitian flux diagonal at both boundaries obeys
\begin{equation}
 M^\dagger\operatorname{diag}(-I,R)M
 =\operatorname{diag}(-H,O).
\end{equation}
Its off-diagonal equation is $-I\overline{M_{11}}M_{12}+R\overline{M_{21}}M_{22}=0$. If reflection and transmission are nonzero, two such forms have the same ratio $R/I$ and are proportional at both boundaries. The proportionality factor cancels from $H|h_{\mathrm{in}}|^2/(I|a_{\mathrm{in}}|^2)$. The rational coefficients of the constructed current preclude conserved oscillatory interference terms between the boundary branches. It therefore has the required boundary-diagonal form.

This argument assumes a complete two-dimensional physical radial space on each perturbative massless EFT branch, boundary-preserving invertible reconstruction, and a conserved physical energy flux diagonal in the corresponding waves. It identifies dimensionless absorption ratios under these assumptions; it does not calculate an absolute Noether energy normalization. The argument is applied at generic $\varepsilon>0$ before taking the limit, and excludes unmixed or exceptional transfer matrices.

For sign calibration, the published static potential gives
\begin{equation}
 C_\ell=\frac{i\eta_T}{4(1/2)^4q}
 (\ell-2)(\ell-1)\ell(\ell+1)(\ell+2)(\ell+3)
 [\ell(\ell+1)-4].
\end{equation}
The analytic-continuation prescription $k_2=-(2/5)C'_2$~\textcolor{blue}{\cite{CanoLove}} gives $k_{2,\sigma}^{T}=-384\sigma\eta_T$. Thus, on the same continuously labeled branches, the static and leading dissipative corrections have the convention-covariant ratio
\begin{equation}
 \frac{\delta(\gamma_\sigma/\Gamma_{\mathrm{GR}})}{k_{2,\sigma}^{T}}
 =-\frac3{16}.
 \label{eq:static-dynamic-calibration}
\end{equation}
The low-frequency incident amplitudes and static growing amplitudes have the common leading GR matching normalization derived above. The same limiting tidal eigenvectors can therefore be used for both response matrices. Magnetic-basis reversal and odd-orientation reversal change the numerator and denominator together. Applying Eq.~\textcolor{blue}{~\eqref{eq:static-dynamic-calibration}} to the independently calibrated project static matrix gives
\begin{equation}
 \delta\left(\frac{\mathsf A_{\mathrm{abs}}}{\Gamma_{\mathrm{GR}}}\right)
 =-\frac3{16}\mathsf K_{2,\mathrm{proj}}^{[1]}
 =-72\eta\sigma_x.
\end{equation}
The static benchmark fixes the combined sign conversion before the dissipative coefficient is compared. This is an operational static-response calibration, rather than an explicit reconstruction of every upstream gauge and tetrad factor. It relies on the common static response prescription, reciprocity, and continuity of the tidal branches. It reproduces the signed action-based matrix without assigning an absorption sign by inspection of the raw Hertz parameter.

\section{Finite-frequency channel structure}\label{sec:finite-structure}
The GR potentials admit the Chandrasekhar factorization~\textcolor{blue}{\cite{Kobayashi}}
\begin{equation}
 V_B=\mathcal W_D^2-\partial_Z\mathcal W_D-16,\qquad
 V_E=\mathcal W_D^2+\partial_Z\mathcal W_D-16,\qquad
 \mathcal W_D=4+\frac{3F}{x(4x+3)}.
\end{equation}
For the action-derived couplings, this structure has a local first-order deformation, $\mathcal Q=\mathcal Q_2$, whose rational coefficients are given in Appendix~\textcolor{blue}{\ref{app:multipoles}}. It acts on solutions of $\mathcal L\mathbf q=0$ through the retained order, where $\mathcal L=\partial_Z^2+\varepsilon^2-\mathsf V-\eta(\mathsf C+\mathsf W\partial_Z)$. It satisfies
\begin{equation}
 [\mathcal L,\mathcal Q]\mathbf q=O(\eta^2),\qquad
 \mathcal Q^2\mathbf q=(16+\varepsilon^2)\mathbf q+O(\eta^2).
 \label{eq:deformed-operator-identities}
\end{equation}
For completeness, these on-shell identities can be checked without expanding a commutator of differential operators. Put $\mathbf y=(\mathbf q,\mathbf q_Z)^{\mathrm T}$ and $\mathsf S_0=\mathsf V-\varepsilon^2\mathsf I$. The first-order radial system is $\mathbf y_Z=\mathsf K\mathbf y$, with
\begin{equation}
 \mathsf K=\begin{pmatrix}0&\mathsf I\\\mathsf S_0+\eta\mathsf C&\eta\mathsf W\end{pmatrix}.
\end{equation}
In the notation $\mathcal Q=\mathsf A+\mathsf B\partial_Z$ of Appendix~\textcolor{blue}{\ref{app:multipoles}}, the induced map on the field and its first derivative is
\begin{equation}
 \mathsf N_Q=\begin{pmatrix}
 \mathsf A&\mathsf B\\
 \partial_Z\mathsf A+\mathsf B(\mathsf S_0+\eta\mathsf C)&
 \mathsf A+\partial_Z\mathsf B+\eta\mathsf B\mathsf W
 \end{pmatrix},
\end{equation}
expanded through $\eta^1$. Direct rational simplification gives
\begin{equation}
 \partial_Z\mathsf N_Q+\mathsf N_Q\mathsf K-\mathsf K\mathsf N_Q=O(\eta^2),
 \qquad\mathsf N_Q^2=(16+\varepsilon^2)\mathsf I_4+O(\eta^2).
\end{equation}
The matrix identities apply to the whole radial solution space through $O(\eta)$. The same calculation checks Hermitian current conservation and the invariance of the two boundary wave subspaces. With $\lambda_\varepsilon=\sqrt{16+\varepsilon^2}$, the projectors $(\mathsf I+s\mathcal Q/\lambda_\varepsilon)/2$ for $s=\pm1$ each select a two-dimensional branch. The coefficients are regular for $x\geq1$, and $\mathcal U_E,\mathcal U_B,g$ vanish at infinity. Acting with $\mathcal Q$ preserves the direction of the boundary waves. At the horizon the relation $\mathsf M_H\mathsf Q_H=\mathsf Q_H^\dagger\mathsf M_H+O(\eta^2)$ gives self-adjointness in the horizon flux metric.

On asymptotic amplitudes, the two matrices are
\begin{equation}
 \mathsf Q_{\mathrm{in}}=4\sigma_x+\varepsilon\sigma_y,
 \qquad\mathsf Q_{\mathrm{out}}=4\sigma_x-\varepsilon\sigma_y,
 \qquad\sigma_y=\begin{pmatrix}0&-i\\i&0\end{pmatrix}.
\end{equation}
Reflecting a state after applying $\mathsf Q_{\mathrm{in}}$ is equivalent, through $O(\eta)$, to applying $\mathsf Q_{\mathrm{out}}$ after reflection, so $\mathsf R\mathsf Q_{\mathrm{in}}=\mathsf Q_{\mathrm{out}}\mathsf R$. Hermiticity of the two endpoint operators then makes $\mathsf R^\dagger\mathsf R$, and hence $\mathsf A_{\mathrm{abs}}=\mathsf I-\mathsf R^\dagger\mathsf R$, commute with $\mathsf Q_{\mathrm{in}}$. Both GR parities have the same absorption $\Gamma_0(\varepsilon)$. Parity maps the scattering problem at $\eta$ into the one at $-\eta$ with $B\mapsto-B$, so the coupling derivative of the absorption matrix is off-diagonal. Commutation with $\mathsf Q_{\mathrm{in}}$ then makes it proportional to that operator:
\begin{equation}
 \mathsf A_{\mathrm{abs}}^{[1]}=\Gamma_0(\varepsilon)
 \left[\mathsf I+\eta c_2(\varepsilon)
 \left(\sigma_x+\frac{\varepsilon}{4}\sigma_y\right)\right].
 \label{eq:finite-matrix}
\end{equation}
Equivalently, the normalized off-diagonal derivative is
\begin{equation}
 \mathcal C_2(\varepsilon)=c_2(\varepsilon)(1-i\varepsilon/4),\qquad
 \lim_{\varepsilon\to0}c_2=-72.
 \label{eq:finite-phase-relation}
\end{equation}
Equation~\textcolor{blue}{\eqref{eq:deformed-operator-identities}} fixes this phase. Diagonalizing the resulting matrix in the eigenbasis of $\mathsf Q_{\mathrm{in}}$ gives
\begin{align}
 \mathbf a_s&=\frac1{\sqrt2}\begin{pmatrix}1\\s e^{i\phi_\varepsilon}\end{pmatrix},
 &\phi_\varepsilon&=\arctan(\varepsilon/4),\nonumber\\
 \gamma_s^{[1]}&=\Gamma_0(\varepsilon)
 \left[1+s\eta c_2(\varepsilon)\sqrt{1+\varepsilon^2/16}\right].
 \label{eq:finite-eigenchannels}
\end{align}
Following a given label $s$ tracks the same operator eigenchannel as the frequency varies. The larger absorbed fraction switches channels when $c_2$ changes sign.

This decomposition establishes the boundary-preserving channels used in the flux-ratio argument for the reduced action. The separate curvature calculation uses the potential in its published variable and the static calibration to relate the conventions.

\section{Field redefinitions and physical invariance}\label{sec:invariance}
\subsection{Flux covariance and generalized eigenvalues}
Let $\mathbf a$ be incoming amplitudes in the asymptotic unit-flux basis. The absorbed fraction is
\begin{equation}
 \Gamma(\mathbf a)=\frac{\mathbf a^\dagger\mathsf A\mathbf a}{\mathbf a^\dagger\mathbf a}.
\end{equation}
Let $\widetilde{\mathbf a}=\mathsf K_\infty\mathbf a$ with $\mathsf K_\infty$ invertible. Substituting $\mathbf a=\mathsf K_\infty^{-1}\widetilde{\mathbf a}$ into the numerator and denominator gives the two flux forms
\begin{equation}\label{eq:congruence}
 \widetilde{\mathsf A}=\mathsf K_\infty^{-\dagger}\mathsf A\mathsf K_\infty^{-1},\qquad
 \widetilde{\mathsf G}=\mathsf K_\infty^{-\dagger}\mathsf K_\infty^{-1}.
\end{equation}
Stationary values of the absorbed fraction in the new coordinates satisfy
\begin{equation}
 \widetilde{\mathsf A}\mathbf v=\gamma\widetilde{\mathsf G}\mathbf v.
\end{equation}
The generalized eigenvalues are those of $\mathsf A$ in unit-flux coordinates. A nonunitary rescaling requires the incident metric $\widetilde{\mathsf G}$ to recover that spectrum.

Write $\mathbf a_\infty=\mathsf T\mathbf a_H$ for the leading static transfer relation, and transform the horizon amplitudes by $\widetilde{\mathbf a}_H=\mathsf K_H\mathbf a_H$. Then
\begin{equation}
 \widetilde{\mathsf T}=\mathsf K_\infty\mathsf T\mathsf K_H^{-1},\qquad
 \widetilde{\mathsf M}_H=\mathsf K_H^{-\dagger}\mathsf M_H\mathsf K_H^{-1}.
\end{equation}
It follows directly that
\begin{equation}
 \widetilde{\mathsf T}^{-\dagger}\widetilde{\mathsf M}_H\widetilde{\mathsf T}^{-1}
 =\mathsf K_\infty^{-\dagger}\mathsf T^{-\dagger}\mathsf M_H\mathsf T^{-1}\mathsf K_\infty^{-1}.
\end{equation}
The factors of $\mathsf K_H$ cancel in this product, leaving the asymptotic transformation in Eq.~\textcolor{blue}{~\eqref{eq:congruence}}.

\subsection{Removing the horizon cross term by a field change}
As an example, use the local redefinition
\begin{equation}
 \widetilde{\mathbf q}=\left[\mathsf I-\frac{54\eta}{x}\sigma_x\right]\mathbf q.
\end{equation}
It approaches the identity at infinity and has $\mathsf K_H=\mathsf I-54\eta\sigma_x$. Through first order,
\begin{equation}
 \widetilde{\mathsf M}_H=\mathsf I,\qquad
 \widetilde{\mathsf T}=\mathsf I+\eta\begin{pmatrix}0&-6\\78&0\end{pmatrix}.
\end{equation}
Consequently,
\begin{equation}
 \widetilde{\mathsf T}^{-\dagger}\widetilde{\mathsf T}^{-1}
 =\mathsf I-72\eta\sigma_x.
\end{equation}
In the new fields, the full $-72\eta$ contribution comes from exterior transfer. The individual coefficients $-108$, $-60$ and $24$ describe the original field convention, and their combination determines the physical absorption.

\subsection{Derivative transformations}
This argument extends to regular perturbative derivative changes. Define $\mathbf y=(\mathbf q,\partial_Z\mathbf q)^T$, so that $\partial_Z\mathbf y=\mathsf L\mathbf y$. For
\begin{equation}
 \widetilde{\mathbf q}=(\mathsf I+\eta\mathsf A)\mathbf q+\eta\mathsf B\partial_Z\mathbf q,
\end{equation}
where $\mathsf A(x,\varepsilon)$ and $\mathsf B(x,\varepsilon)$ are smooth matrices, the transformed phase-space vector is $\widetilde{\mathbf y}=\mathsf P\mathbf y$ with
\begin{equation}
 \mathsf P=\mathsf I_4+\eta\begin{pmatrix}
 \mathsf A&\mathsf B\\
 \partial_Z\mathsf A+\mathsf B(\mathsf V-\varepsilon^2\mathsf I)&\mathsf A+\partial_Z\mathsf B
 \end{pmatrix}.
\end{equation}
On the radial state $\mathbf y$, the current takes the form $j=\mathbf y^\dagger\mathsf J\mathbf y$ with
\begin{equation}
 \mathsf J=\begin{pmatrix}-i\eta\mathsf H&\mathsf M/(2i)\\-\mathsf M/(2i)&0\end{pmatrix}.
\end{equation}
The transformations
\begin{equation}
 \widetilde{\mathsf J}=\mathsf P^{-\dagger}\mathsf J\mathsf P^{-1},\qquad
 \widetilde{\mathsf L}=(\partial_Z\mathsf P)\mathsf P^{-1}+\mathsf P\mathsf L\mathsf P^{-1}
\end{equation}
preserve $\partial_Z\mathsf J+\mathsf L^\dagger\mathsf J+\mathsf J\mathsf L=0$. If the transformation is perturbatively invertible and preserves the interpretation of the boundary waves, its endpoint amplitude maps lead again to Eq.~\textcolor{blue}{~\eqref{eq:congruence}}. At infinity the incoming map is $\mathsf K_{\mathrm{in}}=\mathsf I+\eta\mathsf A_\infty-i\eta\varepsilon\mathsf B_\infty$. Singular changes, transformations introducing additional modes, and changes that alter the boundary conditions are outside this statement.

For a rational transformation involving derivatives, the code verifies the original and transformed current identities exactly. It also checks arbitrary real first-order endpoint mixings symbolically. Applying complex nonunitary changes to the computed finite-frequency matrices gives a maximum relative eigenvalue difference of $5.5\times10^{-16}$ across six algebraic covariance tests.

\section{Dissipative response and coherent illumination}\label{sec:interpretation}
Sec.~\textcolor{blue}{\ref{sec:model}} sets the tidal source and response convention, and Sec.~\textcolor{blue}{\ref{sec:matching}} connects that convention to the horizon flux. Here we use the finite-frequency matrix to calculate absorbed fractions for prescribed incident waves.

For a normalized incident quadrupole $\mathbf a=(\cos\chi,e^{i\delta}\sin\chi)^T$, the finite-frequency result is
\begin{equation}
 \frac{\Gamma^{[1]}(\chi,\delta)}{\Gamma_0}
 =1+\eta c_2\sin(2\chi)
 \left(\cos\delta+\frac{\varepsilon}{4}\sin\delta\right).
 \label{eq:finite-coherent-response}
\end{equation}
These states can be specified as free incoming radiative master data at past null infinity. Taking real parts of the metric perturbations makes the complex relative phase an ordinary phase delay between two real quadrupolar waves. Thus, a narrow-band coherent quadrupole packet provides a physical scattering preparation, without assuming that a generic binary produces that packet.

In particular, the circularly phased parity combinations $\mathbf a_\pm=(1,\pm i)^T/\sqrt2$ have
\begin{equation}
 \frac{\Gamma_\pm^{[1]}}{\Gamma_0}
 =1\pm\frac{\eta\varepsilon c_2}{4},\qquad
 \left.\partial_\eta\Gamma_\pm\right|_0
 =\mp\frac8{25}\varepsilon^7+o(\varepsilon^7).
 \label{eq:quadrature-subleading}
\end{equation}
Inserting $c_2\to-72$ and $\Gamma_0\sim4\varepsilon^6/225$ into Eq.~\textcolor{blue}{~\eqref{eq:quadrature-subleading}} gives the $\varepsilon^7$ term. The relative phase of $\pm\pi/2$ makes the real mixed term vanish for these inputs, so the first nonzero contribution comes from its imaginary part. \textcolor{blue}{\ref{sec:plane-wave}} derives the parity amplitudes for physical plane-wave helicities.

Pure electric and pure magnetic incidence both have zero first-order correction. More generally, for an incident density matrix $\rho$ the normalized fraction is $\Gamma^{[1]}/\Gamma_0=1+\eta c_2\operatorname{tr}[(\sigma_x+\varepsilon\sigma_y/4)\rho]$. The trace term vanishes for the unpolarized state $\rho=\mathsf I/2$.
\begin{figure}[htbp]
\centering\includegraphics[width=.52\linewidth]{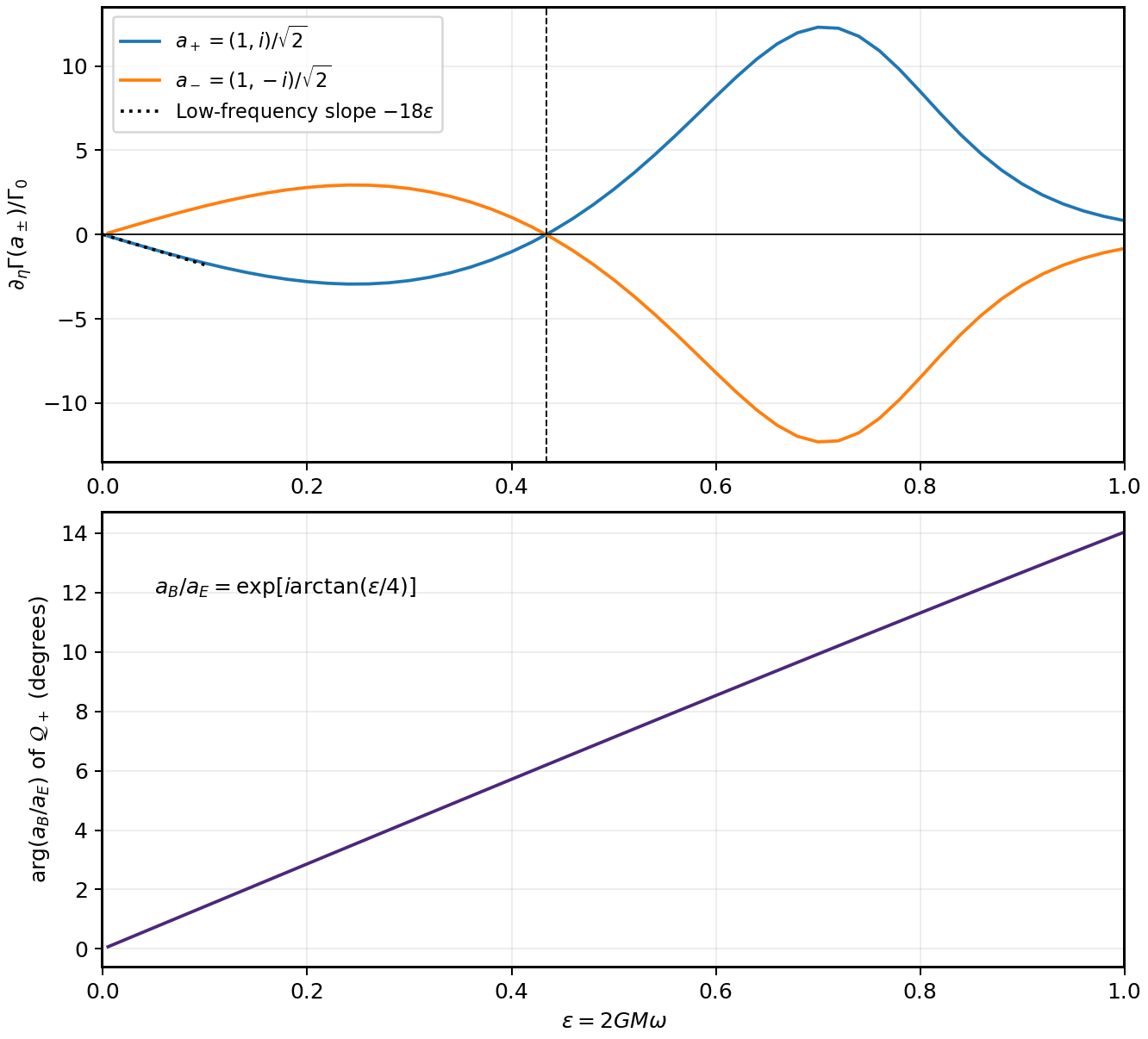}
\caption{Finite-frequency response of specified coherent quadrupolar inputs. Top: coupling derivatives for $(1,\pm i)/\sqrt2$, normalized by exact GR absorption, with the analytic low-frequency slope shown over a short interval. Bottom: the analytic relative phase of the continuous $\mathcal Q_+$ channel. No finite coupling value is assumed.}\label{fig:finite-coherent}
\end{figure}

At low frequency the eigenchannels become $(1,\pm1)^{\mathrm T}/\sqrt2$. Their absorbed fractions split by $144|\eta|\Gamma_0$ at leading order, with the incoming amplitudes and the absorption matrix changing together under a rephasing of the parity basis.

\begin{figure}[htbp]
\centering\includegraphics[width=.72\linewidth]{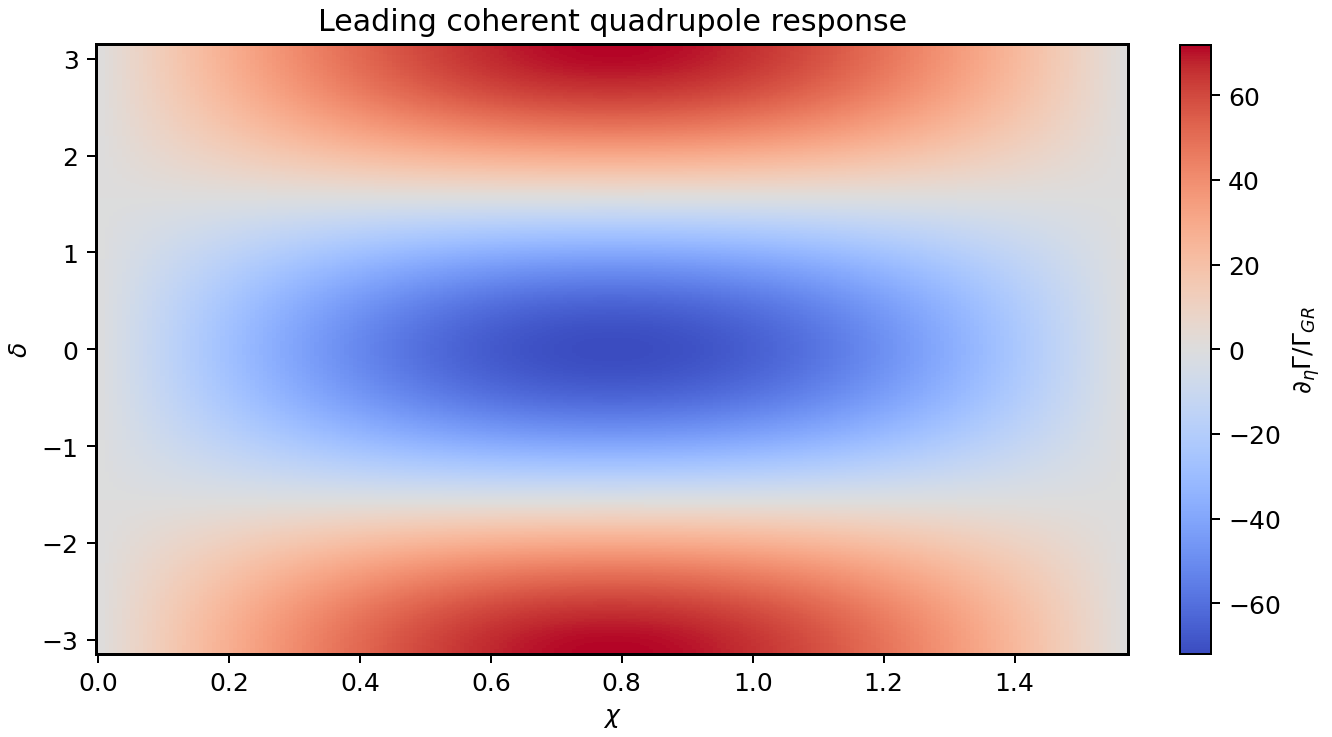}
\caption{Leading coupling derivative of the absorbed fraction normalized to GR, from Eq.~\textcolor{blue}{~\eqref{eq:phase}}. The plot displays a linear-response coefficient, with no finite value of $\eta$ assumed. The amplitude angle specifies the relative weights of electric and magnetic incident quadrupoles.}\label{fig:phase}
\end{figure}

The low-frequency limit of Eq.~\textcolor{blue}{~\eqref{eq:finite-coherent-response}} is
\begin{equation}\label{eq:phase}
 \frac{\Gamma(\chi,\delta)}{\Gamma_{\mathrm{GR}}}
 =1-72\eta\sin(2\chi)\cos\delta
\end{equation}
at leading frequency order and through first order in $\eta$. The extrema occur at equal parity amplitudes with relative phase zero or $\pi$, as illustrated in Fig.~\textcolor{blue}{\ref{fig:phase}}. The vanishing correction for circularly phased inputs in this limit is consistent with their additional frequency suppression in Eq.~\textcolor{blue}{~\eqref{eq:quadrature-subleading}}.

F

\section{Polarization-resolved plane-wave absorption}\label{sec:plane-wave}
\subsection{Angular conventions and incoming master amplitudes}
The parity-odd action is invariant under proper rotations. Consequently, the same $2\times2$ radial matrix acts on each azimuthal member of the $\ell=2$ representation. We denote that azimuthal index by $\mu$ to distinguish it from the mass scale $m=2GM$. For unit-normalized scalar harmonics, use
\begin{align}
 Y_{AB}^{2\mu}&=(D_AD_B+3\Omega_{AB})Y_{2\mu},\nonumber\\
 X_A^{2\mu}&=\varpi_A{}^B D_BY_{2\mu},\qquad
 X_{AB}^{2\mu}=\tfrac12(D_AX_B^{2\mu}+D_BX_A^{2\mu}),
 \label{eq:plane-tensor-harmonics}
\end{align}
where $\Omega_{AB}$ is the unit-sphere metric and $\varpi_{\theta\phi}=\sin\theta$. This fixes $X_\phi[P_2]=+3\cos\theta\sin^2\theta$, agreeing with the project axial metric convention. These $X$ harmonics have the opposite sign to those of Ref.~\textcolor{blue}{\cite{MP}}. Their integrated tensor norms are both $12$, and the even and odd families are orthogonal.

Let $\mathcal E_{2\mu}$ and $\mathcal B_{2\mu}$ be dimensionful radiative master amplitudes multiplying these normalized harmonics. They differ from the earlier dimensionless $P_2$ amplitudes by the common factor $m\sqrt{4\pi/5}$ for the axisymmetric representative. At incoming null infinity the radiative metric is
\begin{equation}
 h_{AB}^{\mathrm{in}}\sim r\sum_{\mu=-2}^{2}
 \big[\mathcal E_{2\mu}Y_{AB}^{2\mu}
 -\mathcal B_{2\mu}X_{AB}^{2\mu}\big]
 e^{-i\omega(t+r_*)},\qquad r_*=mZ.
 \label{eq:plane-incoming-metric}
\end{equation}
The minus sign is fixed by reconstruction, not an arbitrary identification of a circular parity state. Indeed, for an axial radial wave $B\propto e^{s i\omega r_*}$, $s=\pm1$, the leading metric components obey $u\sim s i\omega rB/2$ and $v\sim-i\omega rB/2$. The angular gauge generator $\Lambda\sim-srB/2$ removes these leading components and gives $h_{AB}^{\mathrm{rad}}\sim srB X_{AB}$. Incoming radiation has $s=-1$, whereas outgoing radiation has $s=+1$. The polar radiative coefficient is $+rE$ in both cases. This also agrees with the incoming/outgoing odd-parity sign change in the radiative metric of Ref.~\textcolor{blue}{\cite{MP}} after converting its axial harmonic convention.

Choose a right-handed Cartesian triad $(\mathbf e_1,\mathbf e_2,\mathbf n)$ and define positive-frequency circular waves by
\begin{align}
 h_{ij}^{\mathrm{plane}}&=\operatorname{Re}\left[
 H_h p^{(h)}_{ij}e^{-i\omega(t-\mathbf n\cdot\mathbf r)}\right],\nonumber\\
 p^{(h)}_{ij}&=e_{1i}e_{1j}-e_{2i}e_{2j}
 +ih(e_{1i}e_{2j}+e_{2i}e_{1j}),\qquad h=\pm1.
 \label{eq:plane-helicity-definition}
\end{align}
Thus $p^{(h)*}_{ij}p^{(h)}_{ij}=4$. The labels denote helicities $2h$ in this convention; no convention-dependent right/left naming is required.

Take $\mathbf n$ along the Cartesian polar axis. The incoming spherical wave is supported at its antipode. In an orthonormal tangent frame there, its polarization matrix is $\left(\begin{smallmatrix}1&-ih\\-ih&-1\end{smallmatrix}\right)$. Writing $N=\sqrt{15/(32\pi)}$, one has $Y_{2,2h}=N\sin^2\theta\,e^{2ih\phi}$. At $\phi=0$, the independent tangent components of its tensor harmonic are
\begin{equation}
 (Y_{\hat\theta\hat\theta},Y_{\hat\theta\hat\phi})
 =N(1+z^2,2ihz),\qquad
 (X_{\hat\theta\hat\theta},X_{\hat\theta\hat\phi})
 =N(2ihz,-1-z^2).
\end{equation}
Their direct contractions with the tangential projection of the Cartesian plane polarization are the two polynomials
\begin{equation}
 P_E(z)=N(1+6z^2+z^4),\qquad
 P_X(z)=-4ihNz(1+z^2).
 \label{eq:plane-projection-polynomials}
\end{equation}
Integration by parts in $\int_{-1}^{1}P(z)e^{i\omega rz}\dd z$ gives its incoming endpoint coefficient $-P(-1)/(i\omega r)$. Including the azimuthal integral and dividing by the tensor norm $12$, Eq.~\textcolor{blue}{~\eqref{eq:plane-incoming-metric}} therefore gives
\begin{equation}
 \mathcal E_{2,2h}=\frac{4\pi iN}{3\omega}H_h,\qquad
 \mathcal B_{2,2h}=-ih\mathcal E_{2,2h},\qquad
 \mathcal E_{2\mu}=\mathcal B_{2\mu}=0\quad(\mu\ne2h).
 \label{eq:plane-master-matching}
\end{equation}
A common long-range incident-wave phase does not affect these flux ratios. The normalized incident channel is thus $\mathbf a_h=(1,-ih)^T/\sqrt2$. Reversing the axial harmonic convention changes both this vector and the off-diagonal absorption entries, leaving the cross sections fixed. A rotation of the incidence direction mixes the five $\mu$ amplitudes unitarily and preserves their summed norm.

\subsection{Cross sections and circular asymmetry}
For the Cartesian amplitude in Eq.~\textcolor{blue}{~\eqref{eq:plane-helicity-definition}}, the cycle-averaged incident energy-flux density is
\begin{equation}
 \mathcal I_h=\frac{\omega^2|H_h|^2}{16\pi G}.
\end{equation}
The incoming quadrupole power, using the radiative tensor norms, is
\begin{equation}
 \mathcal P_{\mathrm{in}}^{(\ell=2)}
 =\frac{24\omega^2}{128\pi G}\sum_{\mu=-2}^{2}
 (|\mathcal E_{2\mu}|^2+|\mathcal B_{2\mu}|^2).
\end{equation}
Equation~\textcolor{blue}{\eqref{eq:plane-master-matching}} gives $|\mathcal E_{2,2h}|^2=5\pi|H_h|^2/(6\omega^2)$, so $\mathcal P_{\mathrm{in}}^{(\ell=2)}/\mathcal I_h=5\pi/\omega^2$. This is the quadrupole weight of the standard plane-wave partial-wave normalization~\textcolor{blue}{\cite{Leite2017}}. Contracting the already flux-normalized matrix with $\mathbf a_h$ gives
\begin{align}
 \sigma_h^{[1],(\ell=2)}
 &=\frac{5\pi}{\omega^2}\,
 \mathbf a_h^\dagger\mathsf A_{\mathrm{abs}}^{[1]}\mathbf a_h\nonumber\\
 &=\sigma_0^{(\ell=2)}
 \left[1-h\frac{\eta\varepsilon c_2(\varepsilon)}4\right],
 \qquad\sigma_0^{(\ell=2)}=\frac{5\pi\Gamma_0}{\omega^2}.
 \label{eq:plane-cross-sections}
\end{align}
The superscript $\ell=2$ is essential: these are the quadrupole contributions to the physical plane-wave cross sections, not their full sums over multipoles.

Define the quadrupole circular-absorption asymmetry by
\begin{equation}
 \mathcal A_{\mathrm{circ}}^{[1],(\ell=2)}
 =\left[\frac{\sigma_+^{(\ell=2)}-\sigma_-^{(\ell=2)}}
 {\sigma_+^{(\ell=2)}+\sigma_-^{(\ell=2)}}\right]_{\text{through }\eta^1}
 =-\frac{\eta\varepsilon c_2(\varepsilon)}4.
 \label{eq:plane-circular-asymmetry}
\end{equation}
Substituting the leading GR absorption and $c_2\to-72$ into the partial cross sections and the circular dichroism gives
\begin{align}
 \sigma_0^{(\ell=2)}&\sim\frac{4\pi}{45}m^2\varepsilon^4,\nonumber\\
 \left.\partial_\eta\sigma_h^{(\ell=2)}\right|_0
 &=h\frac{8\pi}{5}m^2\varepsilon^5+o(m^2\varepsilon^5),\nonumber\\
 \left.\partial_\eta\mathcal A_{\mathrm{circ}}^{(\ell=2)}\right|_0
 &=18\varepsilon+o(\varepsilon).
 \label{eq:plane-low-frequency}
\end{align}
For a circular plane wave, $\mathbf a_h^\dagger\sigma_x\mathbf a_h=0$. Its helicity dependence therefore comes from the imaginary mixed entry and carries one extra power of frequency relative to the real interference that splits the $E\pm B$ states.

For an arbitrary elliptically polarized wave, let $H_\pm$ be its Cartesian circular amplitudes and define the normalized circular Stokes fraction
\begin{equation}
 \mathcal V_{\mathrm{circ}}=
 \frac{|H_+|^2-|H_-|^2}{|H_+|^2+|H_-|^2}.
\end{equation}
The two helicities populate orthogonal $\mu=\pm2$ sectors, so their powers add even when the helicity amplitudes have a fixed relative phase. The quadrupole cross section is
\begin{equation}
 \sigma^{[1],(\ell=2)}(\mathcal V_{\mathrm{circ}})
 =\sigma_0^{(\ell=2)}
 \left[1-\frac{\eta\varepsilon c_2}{4}\mathcal V_{\mathrm{circ}}\right].
 \label{eq:plane-stokes}
\end{equation}
Linear polarization and an unpolarized ensemble have $\mathcal V_{\mathrm{circ}}=0$ and hence no first-order quadrupole correction. Circular polarization gives the extrema within plane-wave preparations, although it need not give the extrema among all freely prepared coherent quadrupoles.

\begin{figure}[htbp]
 \centering\includegraphics[width=.52\linewidth]{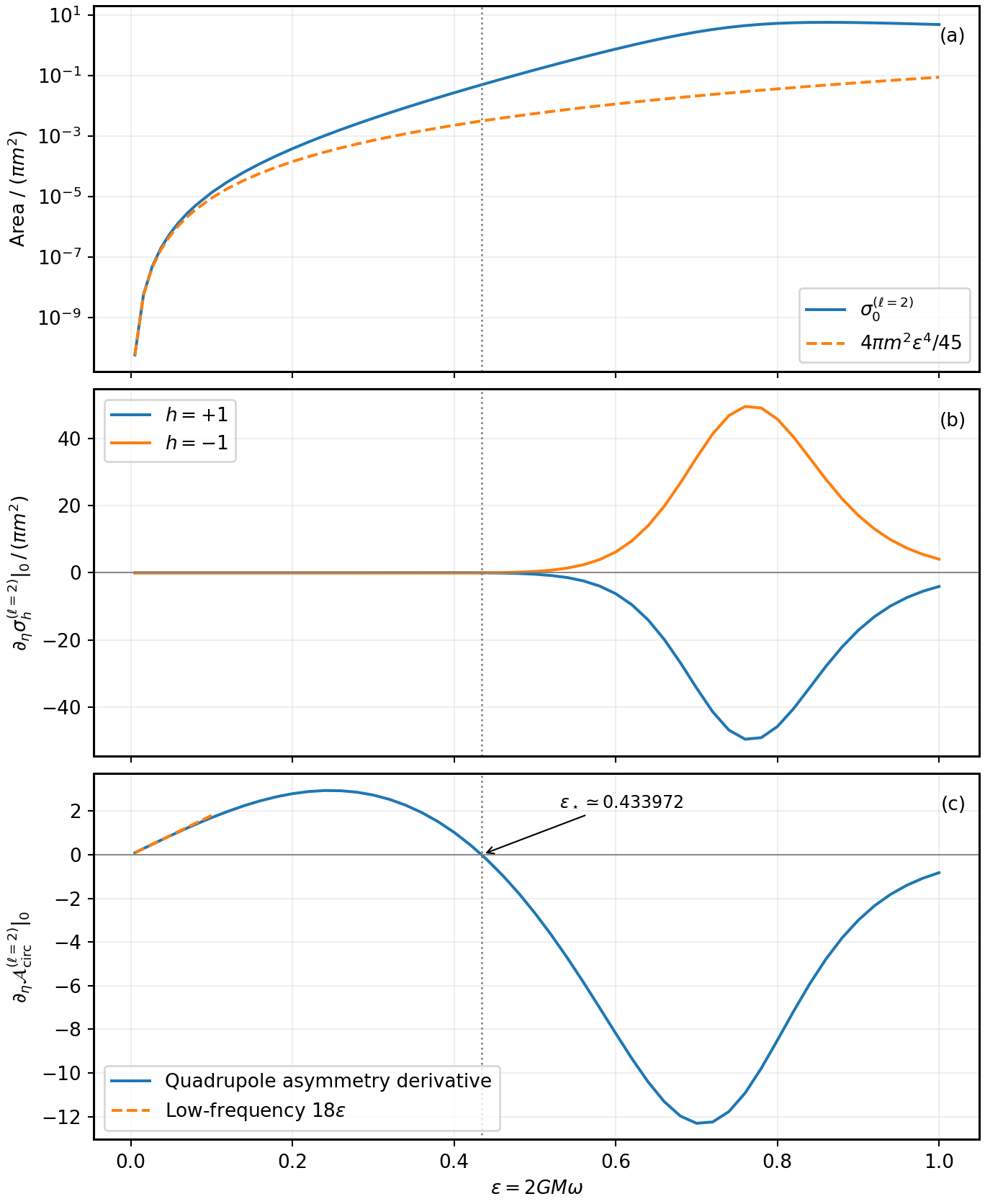}
 \caption{Quadrupole plane-wave cross sections in units of $\pi m^2$. Panel (a) compares the GR cross section with its leading low-frequency limit. Panel (b) gives the cross-section derivative for each helicity in Eq.~\textcolor{blue}{~\eqref{eq:plane-helicity-definition}}. Panel (c) shows the circular-asymmetry derivative and its low-frequency slope. The vertical line marks the zero of $c_2$. All coupling derivatives are evaluated at $\eta=0$.}\label{fig:plane-wave}
\end{figure}

The quadrupole circular asymmetry in Fig.~\textcolor{blue}{\ref{fig:plane-wave}} changes sign at the zero of $c_2$ given in Eq.~\textcolor{blue}{~\eqref{eq:response-null}}. Sec.~\textcolor{blue}{\ref{sec:multipoles}} gives the zero of the finite three-multipole sum.

\section{Finite-frequency calculation and verification}\label{sec:numeric}
We integrate the two homogeneous GR channels together with the inhomogeneous equations for their linear cross corrections. At the horizon, we start with an ingoing Frobenius expansion of order five. At large radius, we match both parities and their driven tails to Jost expansions of order 16 in the scan and 18 in the refined runs. Let $\mathsf U_{\mathrm{in}}$ map the two ingoing horizon amplitudes to the incident amplitudes at infinity. Substituting $\mathbf a_H=\mathsf U_{\mathrm{in}}^{-1}\mathbf A_{\mathrm{in}}$ into the horizon current gives
\begin{equation}
 \mathsf A_{\mathrm{abs}}^{[1]}=
 \left[\mathsf U_{\mathrm{in}}^{-\dagger}\mathsf M_H\mathsf U_{\mathrm{in}}^{-1}\right]_{\text{through }\eta^1}.
\end{equation}
The reflected flux provides a check where the deficit is large enough to resolve by subtraction.

The coefficient $c_2$ changes sign near
\begin{equation}
 \varepsilon_*=0.433972\quad\hbox{(numerically)},\qquad
 \Gamma_0(\varepsilon_*)\simeq0.0018803.
 \label{eq:response-null}
\end{equation}
At $\varepsilon_*$ the term proportional to $\eta$ in Eq.~\textcolor{blue}{~\eqref{eq:finite-matrix}} is zero. The two coherent branches exchange order across this frequency, with common absorption $\Gamma_0(\varepsilon_*)$ at the order calculated here. A finite-coupling crossing would require information about higher orders.

Table~\textcolor{blue}{\ref{tab:frequency-response}} gives the GR fraction and mixed coefficient on either side of the zero.
\begin{table}[htbp]
\caption{GR absorbed fraction $\Gamma_0$ and normalized first-order quadrupole response at selected frequencies. The last two columns give the real coefficient $c_2$ of Eq.~\textcolor{blue}{~\eqref{eq:finite-matrix}} and the imaginary part $\operatorname{Im}\mathcal C_2=-\varepsilon c_2/4$ of the normalized coupling derivative. Values are rounded.}
\label{tab:frequency-response}
\begin{ruledtabular}
\begin{tabular}{rrrr}
$\varepsilon$ & $\Gamma_0$ & $c_2$ & $\operatorname{Im}\mathcal C_2$\\
\colrule
0.010 & $1.83678\times10^{-14}$ & $-71.959266$ & $0.179898$\\
0.050 & $3.3381\times10^{-10}$ & $-70.982471$ & $0.887281$\\
0.100 & $2.68741\times10^{-8}$ & $-67.940180$ & $1.698505$\\
0.200 & $3.05523\times10^{-6}$ & $-55.923799$ & $2.796190$\\
0.400 & $0.000867594$ & $-10.233400$ & $1.023340$\\
0.600 & $0.0547906$ & $54.618026$ & $-8.192704$\\
0.800 & $0.689821$ & $42.492635$ & $-8.498527$\\
1.000 & $0.984515$ & $3.302823$ & $-0.825706$\\
\end{tabular}
\end{ruledtabular}
\end{table}
\begin{figure}[htbp]
\centering\includegraphics[width=.52\linewidth]{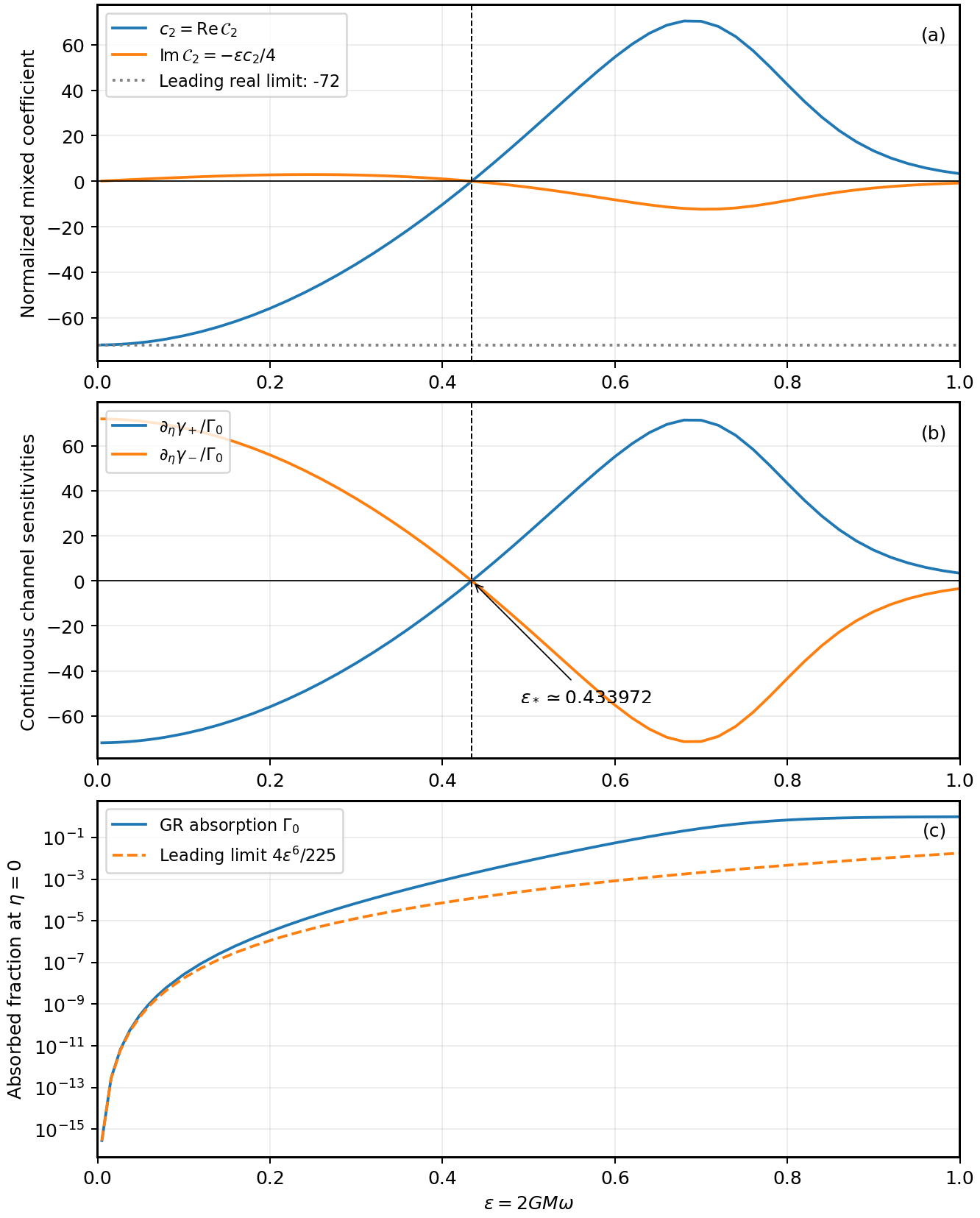}
\caption{Quadrupole scattering over $0.005\leq\varepsilon\leq1$. Panel (a) shows the normalized mixed coefficient. Panel (b) follows the two $\mathcal Q_\pm$ branches through their first-order crossing. Panel (c) compares exact GR absorption with its leading low-frequency form. The curves join the computed points, with the mixing phase set by the analytic relation. The sensitivities are evaluated at $\eta=0$.}\label{fig:finite-scan}
\end{figure}

In the refinements at eight frequencies, we moved the outer boundary from $\varepsilon x_{\max}=60$ to 90, kept 18 Jost orders instead of 16, reduced the relative tolerance from $2\times10^{-12}$ to $10^{-13}$, and halved the horizon offset. The normalized complex coefficient changed by less than $2\times10^{-11}$, and the GR parity mismatch was below $2\times10^{-13}$. These figures measure sensitivity to the tested settings.

We also integrated the equation with the published Teukolsky potential using the current and coupling derivative derived in Sec.~\textcolor{blue}{\ref{sec:teukolsky-check}}. At seven frequencies between 0.05 and 1, the continuous normalized branch shifts differed in absolute value by less than $6\times10^{-7}$. The GR absorption differed relatively by less than $1.3\times10^{-8}$. The two numerical settings for the action equations give roots within about $10^{-14}$ of each other, and the Teukolsky root differs by about $4\times10^{-11}$. Equation~\textcolor{blue}{\eqref{eq:response-null}} quotes the zero to six significant digits. We checked the corrected Frobenius recurrence by substitution in its factored polynomial equation and tested the integration by varying the horizon offset and comparing with GR.

The normalized eigenvalue-splitting coefficient differs from its leading value 72 by 1\%, 5\% and 10\% at approximately $\varepsilon=0.04217$, $0.09440$ and $0.13368$, respectively, on the low-frequency interval. These limits concern the normalized coupling correction. They are not accuracy limits for replacing the exact GR absorption by $4\varepsilon^6/225$, whose frequency corrections are separate.

A finite-coupling application requires the local hierarchy in Eq.~\textcolor{blue}{~\eqref{eq:eft-local-conditions}} and
\begin{equation}
 \Gamma_{\ell,\mathrm{GR}}\,|\eta\,c_\ell(\varepsilon)|
 \sqrt{1+(\varepsilon/\kappa_\ell)^2}
 \ll \min\!\bigl\{\Gamma_{\ell,\mathrm{GR}},\,1-\Gamma_{\ell,\mathrm{GR}}\bigr\}.
 \label{eq:small-response}
\end{equation}
This compares the first-order shift of each absorption eigenvalue with both the GR absorbed fraction and the GR reflected fraction. The higher-multipole diagnostics extend to $\ell=10$ and $\varepsilon=1.2$. For example, at $\ell=10$, $\varepsilon=0.4$, Eq.~\textcolor{blue}{~\eqref{eq:eft-horizon-gradient}} gives $m|\partial_r a_B/a_B|\simeq83.6$, illustrating the radial scale that enters the local EFT test.

\section{Extension to higher gravitational multipoles}\label{sec:multipoles}
\subsection{Fixed-multipole structure and static matching}
The angular Hessian can be reduced symbolically using the Legendre equation, without fixing $\ell$. \textcolor{blue}{~\ref{app:multipoles}} gives the resulting rational master equations and their operator identities. Define
\begin{equation}
 n=\frac{(\ell-1)(\ell+2)}2,\qquad
 \kappa_\ell=\frac{2n(n+1)}3
 =\frac{(\ell-1)\ell(\ell+1)(\ell+2)}6.
\end{equation}
At every fixed $\ell\geq2$, the retained absorption matrix takes the form
\begin{equation}
 \mathsf A_{\ell,\mathrm{abs}}^{[1]}=
 \Gamma_{\ell,\mathrm{GR}}(\varepsilon)
 \left[\mathsf I+\eta c_\ell(\varepsilon)
 \left(\sigma_x+\frac{\varepsilon}{\kappa_\ell}\sigma_y\right)\right].
 \label{eq:general-absorption}
\end{equation}
Here $\Gamma_{\ell,\mathrm{GR}}$ is the exact GR absorbed fraction and $c_\ell$ is real for real positive frequency. The incoming operator is $\kappa_\ell\sigma_x+\varepsilon\sigma_y$; the coherent eigenchannel phase is therefore $\arctan(\varepsilon/\kappa_\ell)$. This statement follows from the symbolic equations, not interpolation between the three multipoles evaluated below.

A static Green integral gives $c_\ell^{\mathrm{LF}}=\lim_{\varepsilon\to0}c_\ell(\varepsilon)$. Write $D=\partial_Z$ and
\begin{align}
 a_\ell&=\frac{(2\ell)!}{(\ell-2)!(\ell+2)!},\nonumber\\
 p_B&=a_\ell x^{\ell+1}
 {}_2F_1(2-\ell,-\ell-2;-2\ell;x^{-1}),\nonumber\\
 q_B&=\frac{x^{-\ell}}{(2\ell+1)a_\ell}
 {}_2F_1(\ell-1,\ell+3;2\ell+2;x^{-1}),\nonumber\\
 p_E&=\frac{(D+\mathcal W_\ell)p_B}{\kappa_\ell},\qquad
 q_E=\frac{(D+\mathcal W_\ell)q_B}{\kappa_\ell},\qquad
 \mathcal W_\ell=\kappa_\ell+\frac{3F}{x(2nx+3)}.
 \label{eq:general-static-basis}
\end{align}
The first hypergeometric series terminates. These fields obey $p_E(1)=p_B(1)=1$, share growing coefficient $a_\ell$, and satisfy $p_iDq_i-(Dp_i)q_i=-1$. The decaying fields have $q_i\sim x^{-\ell}/[(2\ell+1)a_\ell]$. Far-zone matching consequently gives
\begin{equation}
 \Gamma_{\ell,\mathrm{GR}}\sim
 \frac{4\varepsilon^{2\ell+2}}
 {a_\ell^2[(2\ell+1)!!]^2}.
 \label{eq:general-GR-leading}
\end{equation}
In particular, the unit-horizon growing coefficients are $1,6,28$ for $\ell=2,3,4$. Treating all of them as unity would give an incorrect normalization.

Let $C_{ij},W_{ij}$ be the general couplings of \textcolor{blue}{~\ref{app:multipoles}} and define their static sources
\begin{equation}
 S_{EB}=C_{EB}(0)p_B+W_{EB}Dp_B,\qquad
 S_{BE}=C_{BE}(0)p_E+W_{BE}Dp_E.
\end{equation}
For a zero-horizon particular solution $X_i=p_i H_i$, its equation gives $D(p_i^2DH_i)=p_iS_i$. Integrating from the horizon and exchanging the two convergent integrals yields $H_i(\infty)=\int q_iS_i\,\dd Z$. The horizon current coefficient remains $g_\ell(1)=-108$, so
\begin{equation}
 c_\ell^{\mathrm{LF}}=-108-
 \int_1^\infty\frac{q_ES_{EB}+q_BS_{BE}}{F}\,\dd x.
 \label{eq:general-static-coefficient}
\end{equation}
The integrand is at worst logarithmic at the horizon and falls as $x^{-7}$ at infinity, for every fixed $\ell$. Thus no finite-part prescription for a conservative Love coefficient is needed in this absorbed-flux calculation.

Table~\textcolor{blue}{\ref{tab:multipole-results}} lists the exact coefficients. For $\ell=3,4$, the change of variable $u=1/x$ separates rational terms from terms containing $\log(1-u)$. After integration by parts, the latter gives $\pi^2$ through $\int_0^1\log(1-u)\dd u/u=-\pi^2/6$. Direct 70-digit integration of the original convergent integrals checks the analytic results.
\begin{table}[htbp]
 \caption{Leading absorbed fractions, exact mixed coefficients and numerical first-order response zeros. The frequency powers refer to GR; $c_\ell^{\mathrm{LF}}$ is the relative coupling-linear coefficient in Eq.~\textcolor{blue}{~\eqref{eq:general-absorption}}.}\label{tab:multipole-results}
 \begin{ruledtabular}
 \begin{tabular}{clrrr}
 $\ell$ & $\Gamma_{\ell,\mathrm{GR}}$ (leading) & $c_\ell^{\mathrm{LF}}$ & Decimal & $\varepsilon_{\star,\ell}$\\
 \colrule
 2 & $4\varepsilon^6/225$ & $-72$ & $-72$ & $0.433972$\\
 3 & $\varepsilon^8/99225$ & $568392-57600\pi^2$ & $-97.213503$ & $0.686635$\\
 4 & $\varepsilon^{10}/175032900$ & $23876424-2419200\pi^2$ & $-122.967115$ & $0.923181$\\
 \end{tabular}
 \end{ruledtabular}
\end{table}

\subsection{Polarized cross sections at fixed multipole and their finite sum}
At fixed $\ell$, the tensor-harmonic norm is $(\ell-1)\ell(\ell+1)(\ell+2)/2$. The spin-two addition theorem supplies the area factor $\pi(2\ell+1)/\omega^2$~\textcolor{blue}{\cite{MP, Leite2017}}. With helicity $h$, the incident parity amplitudes are $(1,-ih)^T/\sqrt2$, giving
\begin{align}
 \sigma_h^{[1],(\ell)}&=\frac{\pi(2\ell+1)}{\omega^2}
 \Gamma_{\ell,\mathrm{GR}}
 \left[1-h\frac{\eta\varepsilon c_\ell}{\kappa_\ell}\right],\nonumber\\
 \mathcal A_{\mathrm{circ}}^{[1],(\ell)}
 &=-\frac{\eta\varepsilon c_\ell}{\kappa_\ell}.
 \label{eq:general-plane-wave}
\end{align}
For $\ell=2,3,4$, the low-frequency values of $\partial_\eta\mathcal A_{\mathrm{circ}}^{(\ell)}|_0/\varepsilon$ are approximately $18$, $4.860675$ and $2.049452$. Although $|c_\ell^{\mathrm{LF}}|$ increases across these modes, division by $\kappa_\ell$ gives successively smaller circular-asymmetry slopes. The linear correction vanishes for linear polarization and for an unpolarized mixture at each fixed $\ell$.

\begin{figure}[htbp]
 \centering\includegraphics[width=.52\linewidth]{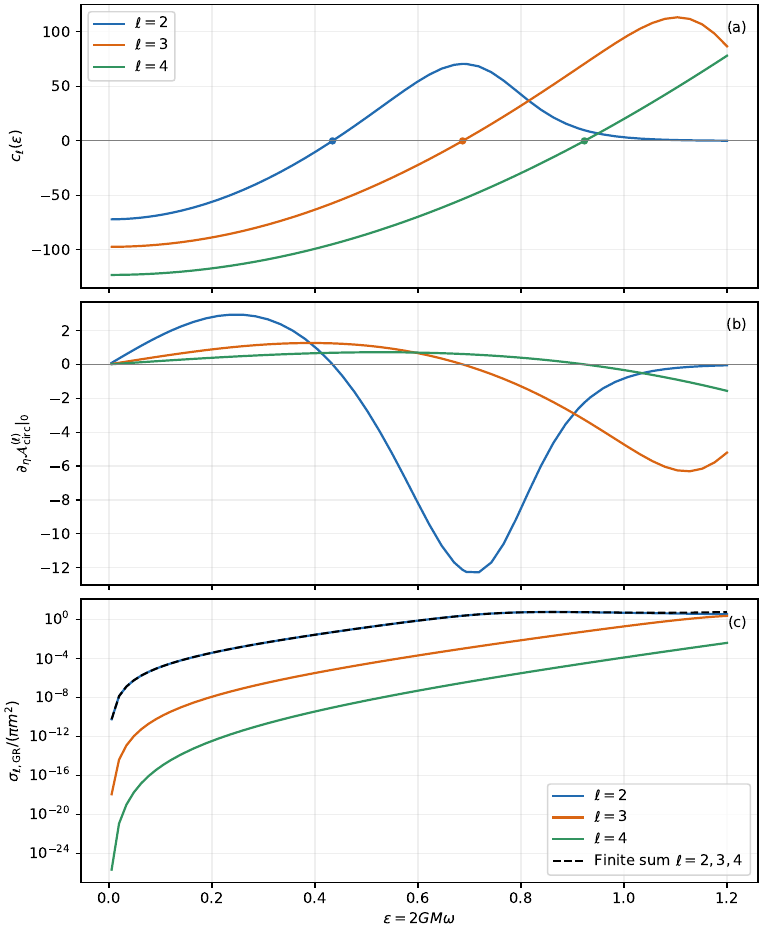}
 \caption{First-order responses for $\ell=2,3,4$. (a) The real mixed coefficient, with numerical response zeros marked. (b) Plane-wave circular-asymmetry derivatives, including the multipole-dependent phase factor $\varepsilon/\kappa_\ell$. (c) GR partial cross sections and their finite $\ell=2,3,4$ sum. The sum is not a controlled replacement for the infinite-multipole cross section. All coupling-dependent curves are derivatives at $\eta=0$.}\label{fig:multipole-response}
\end{figure}

The general equations agree algebraically with the separately reduced $\ell=3,4$ systems. In refinements at six frequencies for each multipole, changes to the two boundary expansions and the integration tolerance shifted the normalized complex coefficient by less than $3\times10^{-11}$. The GR channels agree, and the low-frequency scattering result approaches the static coefficients with an observed correction proportional to $\varepsilon^2$. Figure~\textcolor{blue}{\ref{fig:multipole-response}} shows 57 frequencies for each of $\ell=2,3,4$. The comparisons measure numerical consistency in the tested runs. The independent Teukolsky comparison covers $\ell=2$.

For a finite set $\mathcal S$ of multipoles, the circular-asymmetry derivative is
\begin{equation}
 \left.\partial_\eta\mathcal A_{\mathrm{circ}}^{\mathcal S}\right|_0
 =-\varepsilon\,
 \frac{\sum_{\ell\in\mathcal S}(2\ell+1)
       \Gamma_{\ell,\mathrm{GR}}c_\ell/\kappa_\ell}
      {\sum_{\ell\in\mathcal S}(2\ell+1)\Gamma_{\ell,\mathrm{GR}}}.
 \label{eq:finite-multipole-sum}
\end{equation}
At the quadrupole zero, Eq.~\textcolor{blue}{~\eqref{eq:finite-multipole-sum}} gives approximately $1.70\times10^{-4}$ for $\mathcal S=\{2,3,4\}$. The derivative of this finite sum vanishes near $0.433977$, about $5.06\times10^{-6}$ above the quadrupole value. Contributions from omitted modes would be needed to infer a zero of the full helicity difference. We evaluate the coupling derivative only for the finite sum.

\subsection{Higher-multipole numerical diagnostics}
\label{sec:high-ell-diagnostics}
{
We also evaluated the action-derived coupled equations at the additional
multipoles $\ell=5,6,7,8,9,10$, for three representative dimensionless
frequencies. These calculations extend the finite-multipole diagnostic;
they do not supply an infinite-partial-wave cross section. Let
$d_\ell=|\partial_\eta\lambda_{\ell,+}|_{\eta=0}|$ denote the magnitude
of the first-order absorption-eigenvalue derivative. Table~\textcolor{blue}{\ref{tab:high-ell}}
reports $d_\ell$ and the unperturbed transmission $\Gamma_{\ell,\mathrm{GR}}$.
At each sampled frequency, $d_\ell$ decreases rapidly with increasing
$\ell$. By contrast, the ratio $d_\ell/\Gamma_{\ell,\mathrm{GR}}$
increases over these sampled multipoles; absolute suppression therefore
cannot be used to infer uniform relative perturbative control.
}
\begin{table}[htbp]
\caption{{Additional finite-multipole coupled-channel
numerical diagnostics. These values are obtained from horizon-normalized
scattering amplitudes, and are not independent high-precision
certifications.}}\label{tab:high-ell}
\begin{ruledtabular}
\begin{tabular}{ccrr}
$\ell$ & $\varepsilon$ & $\Gamma_{\ell,\mathrm{GR}}$ & $d_\ell$\\
\colrule
5 & 0.4 & $4.412\times10^{-16}$ & $5.752\times10^{-14}$\\
5 & 0.8 & $5.750\times10^{-11}$ & $4.350\times10^{-9}$\\
5 & 1.2 & $3.554\times10^{-7}$ & $4.179\times10^{-6}$\\
6 & 0.4 & $2.404\times10^{-20}$ & $3.843\times10^{-18}$\\
6 & 0.8 & $1.206\times10^{-14}$ & $1.382\times10^{-12}$\\
6 & 1.2 & $1.602\times10^{-10}$ & $6.621\times10^{-9}$\\
7 & 0.4 & $1.028\times10^{-24}$ & $1.938\times10^{-22}$\\
7 & 0.8 & $2.002\times10^{-18}$ & $3.000\times10^{-16}$\\
7 & 1.2 & $5.774\times10^{-14}$ & $5.007\times10^{-12}$\\
8 & 0.4 & $3.514\times10^{-29}$ & $7.609\times10^{-27}$\\
8 & 0.8 & $2.670\times10^{-22}$ & $4.880\times10^{-20}$\\
8 & 1.2 & $1.682\times10^{-17}$ & $2.142\times10^{-15}$\\
9 & 0.4 & $9.762\times10^{-34}$ & $2.384\times10^{-31}$\\
9 & 0.8 & $2.907\times10^{-26}$ & $6.229\times10^{-24}$\\
9 & 1.2 & $4.017\times10^{-21}$ & $6.623\times10^{-19}$\\
10 & 0.4 & $2.241\times10^{-38}$ & $6.089\times10^{-36}$\\
10 & 0.8 & $2.625\times10^{-30}$ & $6.422\times10^{-28}$\\
10 & 1.2 & $7.985\times10^{-25}$ & $1.598\times10^{-22}$\\
\end{tabular}
\end{ruledtabular}
\end{table}
Repeating these runs with $18$ instead of $16$ Jost orders, moving the outer boundary from $\varepsilon x_{\max}=60$ to $90$, and tightening the integration settings changed the normalized complex coefficient by at most $1.2\times10^{-10}$. The resulting coefficients satisfy the phase relation to within $9\times10^{-12}$. The absolute GR reflection-flux balance residual was below $2\times10^{-13}$ in the refined runs. This residual is much larger than many of the transmissions in Table~\textcolor{blue}{\ref{tab:high-ell}}, so subtraction of the reflected flux from unity cannot independently resolve those transmissions. The higher-multipole results are finite-mode diagnostics.

\subsection{Arbitrary-precision coupled-channel cross-check}
\label{sec:stage6-precision}

We repeated selected calculations at $\varepsilon=0.8$ using a fixed-step Runge--Kutta integrator in arbitrary precision. It shares the action-derived coupling generator and Jost recurrence with the primary calculation. Table~\textcolor{blue}{\ref{tab:stage6-precision}} uses the finest step available in the archived CSVs for each multipole. For $\ell=7$ and 10, the last step halving changes $d_\ell$ by $1.53\times10^{-5}$ and $3.86\times10^{-4}$ relatively, respectively. These changes measure radial discretization sensitivity even when the finest run uses 60-digit arithmetic.

\begin{table}[htbp]
\caption{Fixed-multipole arbitrary-precision checks at $\varepsilon=0.8$. The step $\Delta x$ is rounded. $\Gamma_{E,\ell}$ is the GR electric-channel fraction and $d_\ell$ is the magnitude of the absorption-eigenvalue derivative at $\eta=0$.}
\label{tab:stage6-precision}
\begin{ruledtabular}
\begin{tabular}{ccrrr}
$\ell$ & $\Delta x$ & $\Gamma_{E,\ell}$ & $d_\ell$ & $d_\ell/\Gamma_{E,\ell}$\\
\colrule
5 & $0.003125$ & $5.750\times10^{-11}$ & $4.350\times10^{-9}$ & $75.65$ \\
6 & $0.006250$ & $1.206\times10^{-14}$ & $1.382\times10^{-12}$ & $114.6$ \\
7 & $0.001563$ & $2.002\times10^{-18}$ & $3.000\times10^{-16}$ & $149.8$ \\
8 & $0.006250$ & $2.673\times10^{-22}$ & $4.884\times10^{-20}$ & $182.7$ \\
9 & $0.006250$ & $2.912\times10^{-26}$ & $6.237\times10^{-24}$ & $214.2$ \\
10 & $0.001563$ & $2.625\times10^{-30}$ & $6.423\times10^{-28}$ & $244.7$ \\
\end{tabular}
\end{ruledtabular}
\end{table}

Across these six multipoles, the absolute response decreases while the relative response grows. At $\ell=10$ the latter gives the condition $244.7|\eta|\ll1$ in Eq.~\textcolor{blue}{~\eqref{eq:small-response}} at this frequency.

\FloatBarrier
\section[Astrophysical benchmarks and ringdown sensitivity]{Astrophysical benchmarks and ringdown sensitivity}\label{sec:observational}
\begingroup
Define the coefficient length $L_o=|\alpha_o|^{1/4}$. Restoring $c$, the black-hole rest-frame cyclic frequency $f$ and the dimensionless coupling are
\begin{equation}
 m=\frac{2GM_{\mathrm{ADM}}}{c^2},\qquad
 |\eta|=\left(\frac{L_o}{m}\right)^4,\qquad
 f=\frac{c\,\varepsilon}{2\pi m}=\frac{c^3\varepsilon}{4\pi GM_{\mathrm{ADM}}}
 \simeq (1.616\times10^4\,\mathrm{Hz})\,\varepsilon
 \frac{M_\odot}{M_{\mathrm{ADM}}}.
 \label{eq:astrophysical-scaling}
\end{equation}
For a cosmological source, the detector-frame frequency is $f/(1+z)$, while $\eta$ uses the source-frame mass. At fixed $\varepsilon$ and $\alpha_o$ the circular asymmetry scales as $M_{\mathrm{ADM}}^{-4}$. At fixed physical $f$ in the low-frequency regime, Eq.~\textcolor{blue}{~\eqref{eq:plane-low-frequency}} instead gives $\mathcal A_{\mathrm{circ}}^{[1],(\ell=2)}\simeq18\eta\varepsilon\propto\alpha_o f M_{\mathrm{ADM}}^{-3}$.

Table~\textcolor{blue}{\ref{tab:astrophysical-scales}} uses the measured masses of
Cygnus X-1, the GW150914 remnant, Sgr~A$^*$, and
M87$^*$~\textcolor{blue}{\cite{MillerJonesCygX1, AbbottGW150914Properties, EHTSgrAMass, EHTM87Mass}}.
For illustration, we set $L_o=10\,\mathrm{km}$, following the length
scale used by Cano et al.~\textcolor{blue}{\cite{CFHM}}. With a
parity-odd Wilson coefficient of unit magnitude, this choice gives
$|\alpha_o|=10^4\,\mathrm{km}^4$. At $\varepsilon=0.10$,
Table~\textcolor{blue}{\ref{tab:frequency-response}} gives the GR absorption fraction
$\Gamma_0=2.68741\times10^{-8}$ and the first-order circular asymmetry
$\mathcal A_{\mathrm{circ}}^{[1],(\ell=2)}\simeq1.6985\,\eta$.
The largest asymmetry in Table~\textcolor{blue}{\ref{tab:astrophysical-scales}}, about
$0.11\%$ for the Cygnus X-1 mass, measures the relative difference
between two small quadrupole absorption cross sections. Within the
domain specified by Eqs.~\textcolor{blue}{\eqref{eq:eft-local-conditions}}
and \textcolor{blue}{\eqref{eq:small-response}}, the tabulated magnitudes of $\eta$
and the asymmetry both scale by $(L_o/10\,\mathrm{km})^4$.
The quadrupole response is zero in
Eq.~\textcolor{blue}{\eqref{eq:response-null}} corresponds to
$f_\star\simeq(7.011\times10^3\,\mathrm{Hz})(M_\odot/M_{\mathrm{ADM}})$.

These estimates use the measured masses as inputs to a Schwarzschild
calculation. Predictions for individual spinning black holes require
a rotating scattering calculation that accounts for the helicity
dependence already present in Kerr spacetime in
GR~\textcolor{blue}{\cite{Leite2017}}.
\begin{table}[htbp]
\caption{Source-frame frequency scales and quadrupole absorption for Schwarzschild black holes with the indicated observed masses. The asymmetry is evaluated at $\varepsilon=0.10$ for $L_o=10\,\mathrm{km}$. The frequency $f_\star$ is the zero of the coupling-linear quadrupole response.}
\label{tab:astrophysical-scales}
\begin{ruledtabular}
\begin{tabular}{lrrrrr}
Mass benchmark & $M_{\mathrm{ADM}}/M_\odot$ & $f(0.10)$ [Hz] & $f_\star$ [Hz] & $|\eta|$ & $|\mathcal A_{\mathrm{circ}}^{[1],(\ell=2)}|$ \\
\colrule
Cygnus X-1 & $21.2$ & $76.2$ & $331$ & $6.51\times10^{-4}$ & $1.11\times10^{-3}$ \\
GW150914 remnant & $62$ & $26.1$ & $113$ & $8.90\times10^{-6}$ & $1.51\times10^{-5}$ \\
Sgr~A$^*$ & $4.0\times10^6$ & $4.04\times10^{-4}$ & $1.75\times10^{-3}$ & $5.14\times10^{-25}$ & $8.72\times10^{-25}$ \\
M87$^*$ & $6.5\times10^9$ & $2.49\times10^{-7}$ & $1.08\times10^{-6}$ & $7.36\times10^{-38}$ & $1.25\times10^{-37}$ \\
\end{tabular}
\end{ruledtabular}
\end{table}

\paragraph{Ringdown tests of the same interaction.}
Cano et al.~\textcolor{blue}{\cite{CFHM}} compute the quasinormal-mode
(QNM) shifts produced by the same parity-odd curvature invariant.
In their Eqs.~\textcolor{blue}{(1)--(3)}, its coefficient is
$\lambda_{\mathrm{odd}}L^4$, where $L$ is their EFT length scale.
The magnitude of the frequency splitting is independent of the
orientation convention, so we identify
$|\alpha_o|=|\lambda_{\mathrm{odd}}|L^4$. In units with $c=1$,
this gives $|\alpha_o|/(GM_{\mathrm{ADM}})^4=16|\eta|$.

Setting the parity-even and quartic couplings to zero, their
Eq.~\textcolor{blue}{(67)} gives equal and opposite shifts for the
two branches of the fundamental $\ell=2$ mode. At zero spin, the
complex coefficient is $\sqrt{0.0139-0.0580i}$, whose real part is
approximately $0.192$, in agreement with their Table~\textcolor{blue}{II}. The real
frequency shift of either branch therefore has magnitude
$|\operatorname{Re}(GM_{\mathrm{ADM}}\delta\omega_\pm)|
\simeq0.192\,|\alpha_o|/(GM_{\mathrm{ADM}})^4$.
Taking the separation between the two branches and dividing by the GR
frequency, $\operatorname{Re}(GM_{\mathrm{ADM}}\omega_0)\simeq0.3737$,
gives the leading fractional splitting
\begin{equation}
 \Delta_f(0)=
 \frac{|\operatorname{Re}(\omega_+-\omega_-)|}
 {\operatorname{Re}\omega_0}
 \simeq1.03\,\frac{|\alpha_o|}{(GM_{\mathrm{ADM}})^4}
 \simeq16.4|\eta|.
 \label{eq:odd-qnm-splitting}
\end{equation}
For the $62\,M_\odot$ benchmark this gives a zero-spin fractional splitting of about $1.46\times10^{-4}$ at $L_o=10\,\mathrm{km}$. Rotation changes the QNM shifts and the projection of the excited modes onto the waveform. The splitting measures the separation of two mode frequencies under QNM boundary conditions. The circular asymmetry in Table~\textcolor{blue}{\ref{tab:astrophysical-scales}} measures the difference of horizon fluxes for incident waves at a prescribed real frequency.

For GW150914, the central estimates for the remnant mass and spin are
$M_f=62\,M_\odot$ and
$\chi_f=0.67$~\textcolor{blue}{\cite{AbbottGW150914Properties}}.
Evaluating the parity-odd $(2,2,0)$ fit at this spin gives
$\Omega_{\mathrm{odd}}(0.67)\simeq-0.248+0.263i$%
~\textcolor{blue}{\cite{CFHMRotating2023}}.
The two branches receive opposite shifts,
$GM_f\delta\omega_\pm=\pm[\alpha_o/(GM_f)^4]\Omega_{\mathrm{odd}}(\chi_f)$.
The sign assigned to each branch depends on the orientation convention
and the branch labeling. The GR Kerr fit gives
$\operatorname{Re}(GM_f\omega_{\mathrm{Kerr}})\simeq0.523$%
~\textcolor{blue}{\cite{BertiCardosoWill2006}}.
Dividing the separation of the two real frequencies by the GR value
gives $\Delta_f\simeq1.35\times10^{-4}$ at $L_o=10\,\mathrm{km}$.

For the same event, Chung et al.~\textcolor{blue}{\cite{ChungFineStructure2026}}
report a one-sided 90\% phenomenological upper limit of $\Delta_f=0.326$
in their Table~\textcolor{blue}{1}. This limit is about $2.4\times10^3$ times the predicted
splitting at the benchmark coupling. The comparison uses the central
remnant mass and spin, with $\alpha_o$ fixed by the benchmark choice
$L_o=10\,\mathrm{km}$.

Chung et al.~\textcolor{blue}{\cite{ChungFineStructure2026}} obtain a
90\% upper credible limit of $\Delta_f=0.285$ by assuming a common
fractional frequency splitting across 13 events. Their analysis for
a parity-even cubic interaction gives a 90\% upper limit of
$27.9\,\mathrm{km}$ on the corresponding coupling
length~\textcolor{blue}{\cite{ChungFineStructure2026, MaenautSpectroscopy2026}}.
The conversion from frequency splitting to coupling length depends on
the QNM shifts predicted by the chosen interaction.

For the parity-odd operator $\mathcal O_o$, an event with source-frame
remnant mass $M_i$ and dimensionless spin $\chi_i$ has a predicted
fractional frequency splitting
$\Delta_{f,i}\simeq K_f(\chi_i)|\alpha_o|/(GM_i)^4$.
Here $K_f(\chi_i)$ is the fractional splitting per unit
$|\alpha_o|/(GM_i)^4$, with $K_f(0)\simeq1.03$.
At fixed mass and spin, and for nonzero $K_f(\chi_i)$, a sensitivity
$\delta_f$ to the fractional splitting corresponds to a coupling-length
sensitivity of $L_o\sim GM_i[\delta_f/K_f(\chi_i)]^{1/4}$ in units
with $c=1$. A common value of $\alpha_o$ therefore produces different
splittings for different remnants. The inference must account for
each event's remnant mass and spin.

\paragraph{Single-event ringdown sensitivity for GW250114.}
We use the released GW250114\_082203 posterior samples of Chung et al.~\textcolor{blue}{\cite{ChungFineStructure2026, ChungFineStructureData2026}}. For a given parity-odd coupling, remnant mass, and spin, we use the Kerr
ringdown spectrum of Cano et al.~\textcolor{blue}{\cite{CanoEtAlKerrQNMs2024}}
to predict the fractional shifts in frequency and damping time for both
$(2,2,0)$ branches. We then evaluate the joint posterior density from
GW250114 at those four predicted shifts. If $\widehat\omega=GM_f\omega/c^3$, where $M_f$ is the source-frame remnant mass, the complex mode shifts are $\delta\widehat\omega_\pm=\pm\zeta\Omega_{\mathrm{odd}}(\chi_f)$ to first order, with $\zeta=|\alpha_o|/(GM_f/c^2)^4$. Here $\chi_f$ is the dimensionless remnant spin and $\Omega_{\mathrm{odd}}$ is the tabulated dimensionless parity-odd QNM correction. With the convention $\omega=2\pi f-i/\tau$, the fractional shifts used in the projection are
\begin{equation*}
\delta f_\pm =
\frac{\operatorname{Re}\delta\widehat\omega_\pm}{\operatorname{Re}\widehat\omega_{\mathrm{Kerr}}},
\qquad
\delta\tau_\pm =
-\frac{\operatorname{Im}\delta\widehat\omega_\pm}{\operatorname{Im}\widehat\omega_{\mathrm{Kerr}}}.
\end{equation*}
We weight the two assignments of the phenomenological branches to the predicted modes equally. The projection inherits the relative excitation phase assumption in the released waveform analysis.

{
From the released posterior samples of the binary parameters, we retain
those with a mass ratio $m_1/m_2\leq4$ and with both component spin
magnitudes no greater than $0.8$. For each retained sample, we use
NRSur7dq4Remnant~\textcolor{blue}{\cite{VarmaNRSur7dq4}} to estimate the
remnant mass and spin. We convert the detector-frame remnant mass
$M_f^{\mathrm{det}}$ to the source-frame mass $M_f$ using
$M_f=M_f^{\mathrm{det}}/(1+z)$, where $z$ is the source redshift.
We denote the magnitude of the remnant's dimensionless spin by $\chi_f$.  The binary-parameter priors of the released analysis induce joint weighting in $(M_f,\chi_f)$ through this map. We retain that weighting without assigning separate priors to $M_f$ and $\chi_f$ or dividing by an induced remnant prior.

We estimate the joint density of $\ln(M_f/M_\odot)$, $\chi_f$ and the four fractional shifts with a six-dimensional Gaussian kernel. We integrate this density along the predicted shifts over the fixed domain $61.49\lesssim M_f/M_\odot\lesssim64.54$ and $0\leq\chi_f\leq0.70$. The mass edges are the $0.5$th and $99.5$th percentiles of the reconstructed source-frame mass samples. These bounds define the integration domain for every coupling value. The joint density provides the weighting within it, including the correlations between the remnant variables and the shifts. The four phenomenological shift priors are uniform over the region used below.
}

For each chosen $\zeta_{\max}$, we adopt a prior uniform in $|\alpha_o|$ from zero to $\zeta_{\max}(GM_{f,\min}/c^2)^4$, where $M_{f,\min}$ is the lower edge of the retained mass interval. {
This enforces $\zeta\leq\zeta_{\max}$ for every retained remnant mass, with saturation possible at the lower mass edge. For a Schwarzschild black hole of the same mass, the mass-scaling
relation in Eq.~\textcolor{blue}{\eqref{eq:astrophysical-scaling}} gives
\begin{equation*}
 \zeta=16|\eta|,\qquad
 108|\eta|=\frac{27}{4}\zeta.
\end{equation*}
The ceilings $\zeta_{\max}=0.10$ and $0.05$ thus allow the Schwarzschild kinetic correction to reach $0.675$ and $0.3375$, respectively. Both values preserve positivity of the linearized Schwarzschild Hessian, but neither ceiling establishes the small-correction hierarchy throughout its prior support. The coefficient $108$ comes from the Schwarzschild calculation and supplies a reference for the rotating analysis. It does not determine the convergence of the Kerr QNM expansion. For example, limiting this Schwarzschild correction to $0.10$ would require $\zeta_{\max}\leq 0.10/6.75\simeq0.0148$. This is an illustrative cutoff obtained from a specified tolerance on the linear kinetic correction.
}

The one-sided 90\% upper quantiles are
\begin{equation*}
\begin{array}{c|cc}
\zeta_{\max} &
|\alpha_o|_{90}\;[\mathrm{km}^4] &
L_{o,90}\;[\mathrm{km}]\\
\hline
0.05 & 2.88\times10^6 & 41.2\\
0.10 & 4.71\times10^6 & 46.6
\end{array}
\end{equation*}
{
Figure~\textcolor{blue}{\ref{fig:gw250114-prior-posterior}} shows the normalized prior and projected posterior for each ceiling. The shift in the 90\% quantiles shows the sensitivity of the linearized single-event projection to the coupling prior. An EFT-controlled limit would require a justified spin-dependent range for the first-order QNM shifts, including an assessment of higher-order corrections, and a projection restricted to that range.
}
The accompanying reproduction script regenerates the quantiles and the figure from the public data. Testing the excitation of the parity-mixed modes in a theory-specific waveform would require a dedicated strain analysis.

\begin{figure}[htbp]
\centering
\includegraphics[width=.70\linewidth]{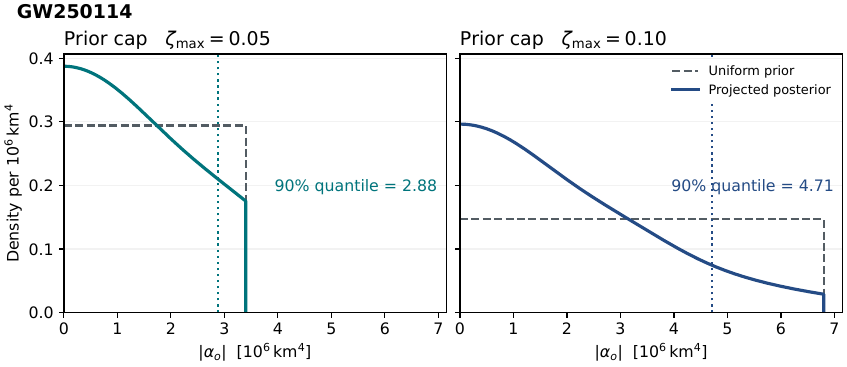}
\caption{Normalized prior and projected posterior of the magnitude of the parity-odd cubic coupling for GW250114. The panels use the same public samples and two prior ceilings to illustrate the sensitivity of the first-order projection. The dotted lines mark the one-sided 90\% quantiles within those priors.}
\label{fig:gw250114-prior-posterior}
\end{figure}

\paragraph{Relative likelihood without a coupling prior.}
\begingroup
Figure~\textcolor{blue}{\ref{fig:gw250114-relative-likelihood}} gives the GW250114 projection before applying either prior on $a=|\alpha_o|$. Write $u=(\ln(M_f/M_\odot),\chi_f)$, let $\mathcal D$ be the fixed remnant mass and spin domain specified above, and let $\boldsymbol{\delta}_s(a,u)$ be the four predicted fractional shifts for branch assignment $s$. With $p_{\mathrm{pub}}(u,\boldsymbol{\delta}\mid d)$ the joint density estimated from the released samples and $\pi_{\mathrm{sh}}(\boldsymbol{\delta})$ their prior density for the four shifts, the projected likelihood is proportional to
\begin{equation*}
 \mathcal L_{\mathrm{proj}}(a)\propto
 \frac{1}{2}\sum_{s=\pm1}\int_{\mathcal D}\dd^2u\,
 \frac{p_{\mathrm{pub}}\bigl(u,\boldsymbol{\delta}_s(a,u)\mid d\bigr)}
      {\pi_{\mathrm{sh}}\bigl(\boldsymbol{\delta}_s(a,u)\bigr)} .
\end{equation*}
The four released shift priors are independent uniforms on $[-0.8,1.0]$. All shifts used in the figure lie inside this support, where the denominator is constant and cancels upon division by $\mathcal L_{\mathrm{proj}}(0)$. The projection retains the weighting of the remnant and other nuisance parameters inherited from the public analysis. It uses the same fixed domain for every $a$.

At the two prior ceilings of Fig.~\textcolor{blue}{\ref{fig:gw250114-prior-posterior}}, $|\alpha_o|=3.40\times10^6$ and $6.80\times10^6\,\mathrm{km}^4$, the relative likelihood is $0.453$ and $0.0976$, respectively. The curve extends to $1.2\times10^7\,\mathrm{km}^4$ without a coupling cutoff. Assessing the accuracy of the linearized spectrum at larger couplings requires higher-order corrections.
\endgroup

\begin{figure}[htbp]
\centering
\includegraphics[width=.56\linewidth]{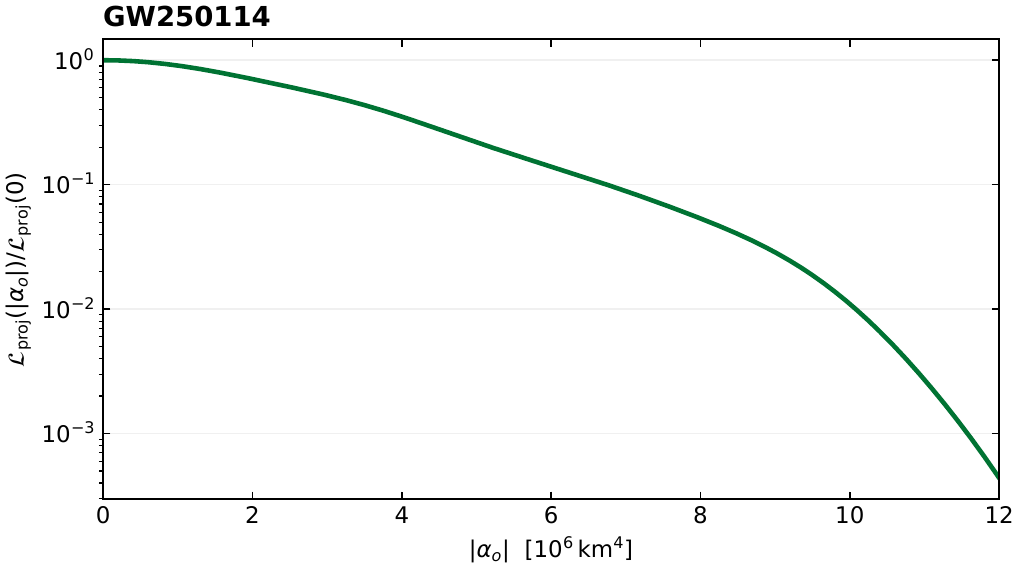}
\caption{Projected GW250114 likelihood relative to its GR value, before applying either EFT-motivated prior on $|\alpha_o|$. The curve uses the same remnant mass and spin domain and the same first-order spectrum as Fig.~\textcolor{blue}{\ref{fig:gw250114-prior-posterior}}.}
\label{fig:gw250114-relative-likelihood}
\end{figure}
\endgroup
\FloatBarrier

\section{Discussion and conclusions}\label{sec:discussion}

The parity-odd cubic interaction changes absorption through interference between electric and magnetic gravitational waves. The deformed Chandrasekhar symmetry fixes the interference phase at each fixed multipole. The static matching determines the low-frequency magnitude, with the quadrupole value $-72$ arising from the horizon flux and exterior transfer together. Their combination is invariant under regular changes of the master variables. The independent quadrupole Teukolsky calculation reproduces the leading coefficient after static sign calibration and gives a real-frequency check of the quadrupole response.

A circular plane wave probes the imaginary part of the mixed entry. This gives its coupling-linear asymmetry an additional factor of frequency at low frequency relative to the splitting of the coherent $E\pm B$ states. The response zeros found for $\ell=2,3,4$ are zeros of the first coupling derivative. The constructed three-mode sum also has a zero, whose position refers to that finite set. Extending it to the full plane-wave result requires control of the large-$\ell$ tail and of the EFT expansion across the contributing multipoles.

The rank-two reduced kinetic Hessian describes the GR-connected tensor modes in the domain of the EFT. {
The unreduced mixed primary constraint bracket also has rank two in the metric ansatz, despite the vanishing unreduced acceleration Hessian. A physical mode count or a stability result for the unreduced equations would require incorporating the remaining constraints.
}

{
The mass benchmarks in Sec.~\textcolor{blue}{\ref{sec:observational}} show that the circular quadrupole asymmetry is strongest for the stellar-mass benchmarks at fixed coupling and dimensionless frequency. The predicted GW150914 ringdown splitting at the illustrative coupling length lies well below the reported sensitivity.

For GW250114, the projected likelihood is suppressed at both prior ceilings relative to its GR value, before applying either coupling prior. The inferred 90\% upper quantiles depend on the ceiling, and a controlled Kerr bound requires an assessment of higher-order QNM shifts over the retained spin range.
}

\FloatBarrier
\appendix
\section{General-multipole action and channel identities}\label{app:multipoles}
\subsection{Symbolic angular reduction and normalization}
In the angular ansatz, use $P_\ell(z)$ in place of $P_2$ and $(1-z^2)P_\ell'(z)$ for the axial harmonic. Set $L=\ell(\ell+1)$ and treat $P^{(j)}$ as independent during differentiation. For each monomial in the time and radial derivatives, apply the angular Euler operator to its quadratic coefficient $v$:
\begin{equation}
 \mathcal E_P[v]=\sum_j(-\partial_z)^j
       \frac{\partial v}{\partial P^{(j)}}.
\end{equation}
Using the Legendre equation gives $\mathcal E_P[v]=2f_v(L)P_\ell$. Homogeneity of $v$ gives $2v=P_\ell\mathcal E_P[v]+\partial_z\mathcal B_v$ after integration by parts. The combined boundary term $\mathcal B_v$ vanishes when evaluated with the regular endpoint values
\begin{equation}
 P_\ell^{(j)}(1)=\frac{1}{2^j j!}
 \prod_{k=0}^{j-1}[L-k(k+1)],\qquad
 P_\ell^{(j)}(-1)=(-1)^{\ell+j}P_\ell^{(j)}(1).
\end{equation}
Orthogonality now gives $\int\dd\Omega\,v=4\pi f_v(L)/(2\ell+1)$. We check the reduction symbolically on all 51 angular monomials at general $L$. The integrated mixed Hessian retains 50 terms, each with a coefficient proportional to $L$ times a polynomial linear in $L$. The archive gives the Hessian and the endpoint proof. Direct contractions at $\ell=3,4$ check the corresponding specializations of the symbolic action.

For the real $P_\ell$ representative, the GR quadratic kinetic coefficient before $m^2/(16\pi G)$ is
\begin{equation}
 \mathcal N_\ell=\frac{\pi(\ell-1)\ell(\ell+1)(\ell+2)}{2(2\ell+1)}.
\end{equation}
Dividing the mixed angular action by $\mathcal N_\ell$ sets the master-field normalization. Its boundary term determines $j_\ell$, and the average outward power is
\begin{equation}
 \mathcal P_\ell=
 \frac{(\ell-1)\ell(\ell+1)(\ell+2)}{32(2\ell+1)G}\,
 \varepsilon j_\ell.
\end{equation}
This is the general $P_\ell$ version of the radiative and reduced-action normalization in Sec.~\textcolor{blue}{\ref{sec:energy-normalization}}, subject to the same regular order-reduction assumptions.

\subsection{Explicit rational master equations}
Let $n=(L-2)/2$, $\Delta_\ell=2nx+3$ and $\mathbf q_\ell=(E_\ell,B_\ell)^T$. The equation retains the form of Eq.~\textcolor{blue}{~\eqref{eq:wave}}, with
\begin{align}
 V_E&=F\frac{8n^2(n+1)x^3+12n^2x^2+18nx+9}{x^3\Delta_\ell^2},\nonumber\\
 V_B&=F\left[\frac{2(n+1)}{x^2}-\frac3{x^3}\right],\nonumber\\
 C_{EB}&=-\frac{72(x-1)\mathcal P_E}{x^{10}\Delta_\ell^2},\qquad
 C_{BE}=-\frac{72(x-1)\mathcal P_B}{x^{10}\Delta_\ell^2},\nonumber\\
 W_{EB}&=-\frac{144(x-1)}{x^8\Delta_\ell^2}
 \big[(32n^2+90n)x^2+(108-12n)x-63\big],\nonumber\\
 W_{BE}&=-\frac{144(x-1)[(2n+9)x-6]}{x^8\Delta_\ell},
 \label{eq:general-couplings}
\end{align}
where
\begin{align}
 \mathcal P_E={}&6x^4\Delta_\ell^2\varepsilon^2
 -4n(n^2+41n+117)x^3\nonumber\\
 &+(176n^2+666n-540)x^2+(1044-135n)x-450,\nonumber\\
 \mathcal P_B={}&6x^4\Delta_\ell^2\varepsilon^2
 -4n(n-9)(n+1)x^3\nonumber\\
 &-6n(8n+1)x^2+(27-51n)x-36.
\end{align}
These equations follow by substituting the general GR reconstruction into the mixed vertex and perturbatively varying and order reducing it. Their specialization agrees exactly with all four independently reduced couplings at each of $\ell=2,3,4$.

The action-derived current is
\begin{align}
 j_\ell&=\operatorname{Im}\big[
 \mathbf q_\ell^\dagger(\mathsf I+\eta g_\ell\sigma_x)D\mathbf q_\ell
 +\eta\mathbf q_\ell^\dagger\mathsf H_\ell\mathbf q_\ell\big],\nonumber\\
 \mathsf H_\ell&=\begin{pmatrix}0&h_\ell\\-h_\ell&0\end{pmatrix},\qquad
 g_\ell=-\frac{108[(2n+6)x-3]}{x^6\Delta_\ell},\nonumber\\
 h_\ell&=\frac{36(x-1)}{x^8\Delta_\ell^2}
 \big[4n(7n+18)x^2+(81-6n)x-45\big].
 \label{eq:general-current}
\end{align}
The identities $Dg_\ell=-(W_{EB}+W_{BE})/2$ and $C_{EB}-C_{BE}+g_\ell(V_B-V_E)+2Dh_\ell=0$ hold symbolically in $n$. At the horizon, $g_\ell=-108$ and $h_\ell=0$; at infinity both vanish. The universal horizon coefficient alone does not fix $c_\ell^{\mathrm{LF}}$, because the transfer contribution depends on the multipole.

\subsection{Deformed operator and the frequency-dependent phase}
The operator is
\begin{equation}
 \mathcal Q_\ell=\begin{pmatrix}
 \eta(\mathcal U_E+g_\ell D)&D+\mathcal W_\ell\\
 -D+\mathcal W_\ell&\eta(\mathcal U_B-g_\ell D)
 \end{pmatrix},
\end{equation}
with
\begin{align}
 \mathcal U_E&=-\frac{108\varepsilon^2}{x^4}
 +\frac{12\mathcal R_E}{x^8\Delta_\ell^2},\qquad
 \mathcal U_B=\frac{108\varepsilon^2}{x^4}
 -\frac{12\mathcal R_B}{x^8\Delta_\ell},\nonumber\\
 \mathcal R_E={}&\frac83n^2(n+1)(7n+18)x^4
 +4n(n+1)(2n+9)x^3\nonumber\\
 &+[6n(n+1)+108]x^2-189x+81,\nonumber\\
 \mathcal R_B={}&\frac43n(n+1)(7n+18)x^3
 +(-10n^2+56n+198)x^2\nonumber\\
 &-(66n+315)x+117.
 \label{eq:general-Q-coefficients}
\end{align}
Using the general rational couplings gives, on retained solutions,
\begin{equation}
 [\mathcal L_\ell,\mathcal Q_\ell]\mathbf q_\ell=O(\eta^2),\qquad
 \mathcal Q_\ell^2\mathbf q_\ell
 =(\kappa_\ell^2+\varepsilon^2)\mathbf q_\ell+O(\eta^2).
\end{equation}
An independent four-dimensional jet-space matrix audit checks these relations, current conservation, and both boundary wave subspaces symbolically in $n$. All coefficients are regular in the exterior for $\ell\geq2$. The two perturbative radial channels are projected by $(\mathsf I\pm\mathcal Q_\ell/\sqrt{\kappa_\ell^2+\varepsilon^2})/2$. For ingoing waves, the coefficient of $\eta$ in the horizon operator is diagonal with entries $z_H,-z_H$, where $z_H=84\kappa_\ell-108\varepsilon^2+108i\varepsilon$. The full horizon operator $\mathsf Q_{\ell,H}$ is self-adjoint with respect to the horizon flux metric through first order:
\begin{equation}
 \mathsf M_H\mathsf Q_{\ell,H}
 =\mathsf Q_{\ell,H}^\dagger\mathsf M_H+O(\eta^2),
 \qquad \mathsf M_H=\mathsf I-108\eta\sigma_x .
\end{equation}

At infinity,
\begin{equation}
 \mathsf Q_{\ell,\mathrm{in}}=\kappa_\ell\sigma_x+\varepsilon\sigma_y,
 \qquad
 \mathsf Q_{\ell,\mathrm{out}}=\kappa_\ell\sigma_x-\varepsilon\sigma_y.
\end{equation}
The reflection matrix intertwines the two operators at infinity, so the Hermitian absorption matrix commutes with $\mathsf Q_{\ell,\mathrm{in}}$. For a parity-odd interaction, the first-order diagonal entries are zero. The remaining entries then obey Eq.~\textcolor{blue}{~\eqref{eq:general-absorption}}, with $\operatorname{Im}\mathcal C_\ell=-(\varepsilon/\kappa_\ell)\operatorname{Re}\mathcal C_\ell$ for the normalized mixed derivative. The argument applies to the order-reduced massless branch at fixed $\ell$.

\FloatBarrier
\section*{Data and code availability}
The accompanying archive \path{Mixed_Multipole_PRD_Reproducibility_Final.zip}
contains the symbolic angular reduction, reduced-action and current
checks, static integrals, the numerical scattering grids and response
zeros, and the scripts used to generate the figures. Its \path{stage6/}
directory contains the arbitrary-precision solver and CSV records used
in Table~\textcolor{blue}{\ref{tab:stage6-precision}}. The \path{submission_checks/} directory contains the mixed-Hessian check and the higher-multipole diagnostics. The archive README describes
dependencies and reproduction commands. The astrophysical examples use published mass estimates, and quote published ringdown constraints. The calculations use no event-level strain data.

\end{document}